\documentclass[lettersize,journal]{IEEEtran}
\usepackage[T1]{fontenc}
\usepackage{amsmath,amsfonts}
\usepackage[caption=false,font=footnotesize]{subfig}
\usepackage{textcomp}
\usepackage{stfloats}
\usepackage{url}
\usepackage{bm}
\newcommand{\hide}[1]{}
\usepackage{verbatim}
\usepackage{cite}
\usepackage{booktabs}
\usepackage{array}
\usepackage{makecell}
\usepackage{graphicx} % for \resizebox if needed
\usepackage{diagbox}
\usepackage{multirow}
\usepackage{nicematrix}
\newsavebox{\generativeDiagHeader}
\begin{document}

\title{Neural Decoding for Brain--Machine Interfaces: A Review and Roadmap via the Lens of Signal Separation}

\author{Yangang Li, Yueming Wang
	
	\thanks{Yangang Li is with the Nanhu Brain-Computer
		Interface Institute, Hangzhou, China
		(e-mail: yangangli@zju.edu.cn).}
	
	\thanks{Yueming Wang is with the College of Computer
		Science, Zhejiang University, Hangzhou, China,
		and also with the Nanhu Brain-Computer Interface
		Institute, Hangzhou, China
		(e-mail: ymingwang@zju.edu.cn).}
	
	\thanks{Corresponding authors:
		Yangang Li and Yueming Wang.}
}

\maketitle

\begin{abstract}
	Neural decoding for intracortical brain--machine
	interfaces (BMIs) faces two persistent challenges:
	achieving high within-domain accuracy and
	maintaining cross-domain robustness.
	Substantial trial-to-trial variability and
	limited understanding of complex neural
	structures and their roles in behavioral
	encoding complicate decoder design, while
	cross-session nonstationarity undermines
	robustness.
	We classify existing decoders and analyze them
	through two complementary lenses: neural signal
	separation and the model--objective--algorithm
	triad.
	The former considers an idealized additive decomposition
	of neural observations subject to two conditions:
	the relevant component retains all information
	in the observations about the target behavior,
	whereas the irrelevant component carries none.
	Although these components are generally unknown,
	these ideal conditions provide a conceptual
	reference for examining how decoders may exploit
	relevant information and handle irrelevant
	variability.
	The latter examines how modeling assumptions,
	objectives, and algorithms facilitate or
	limit these processes.
	Our analyses show why accurate modeling
	of marginal neural distributions need not
	yield accurate decoding and why cross-domain
	marginal alignment need not recover correct
	neural--behavioral correspondence.
	To move from conceptual analysis to empirical
	investigation, we propose the
	Separation--Diagnosis--Design (SDD) loop
	as a research roadmap.
	Guided by empirical criteria informed by
	the ideal conditions, we advocate estimating
	both components using expressive models while avoiding
	unnecessarily restrictive structural assumptions.
	Subsequent diagnosis characterizes their structures,
	investigates potential explanatory factors, and
	examines cross-domain changes to inform faithful
	neural modeling and principled decoder design.
	Evaluations of separation quality and decoding
	performance guide iterative refinement toward
	a deeper understanding of neural encoding
	and more accurate and robust decoders.
\end{abstract}

\begin{IEEEkeywords}
	Brain--machine interfaces, neural decoding,
	signal separation, model--objective--algorithm
	triad, separation--diagnosis--design loop.
\end{IEEEkeywords}

\section{Introduction}

Brain--machine interfaces (BMIs) translate neural
activity into control signals for external devices,
offering the potential to restore motor and communication
functions for people with paralysis.
Recent advances in intracortical BMIs have enabled
handwriting and speech decoding
\cite{willett2021high,willett2023high,card2024accurate,wairagkar2025instantaneous}.
These applications rely on neural decoders
to infer intended behavior from recorded
neural activity.
This review focuses on intracortical neural
decoding, with an emphasis on spiking activity.

Despite these advances, neural decoding faces
two persistent challenges: achieving high within-domain
accuracy and maintaining cross-domain robustness.
Neural responses can vary substantially across
trials, even under the same behavioral and
recording conditions \cite{churchland2010stimulus}.
Neural activity also exhibits complex statistical
and dynamical structures, whose roles in behavioral
encoding remain incompletely understood \cite{churchland2012neural,pandarinath2018inferring,li2024revealing}.
This variability, coupled with our limited
understanding of neural encoding, complicates
the design of accurate within-domain decoders.
Across recording sessions, changes in recorded
neural activity or in its relationship with behavior
can compromise the performance of previously
trained decoders \cite{sussillo2016making,gallego2020long,
	degenhart2020stabilization}.
Both challenges raise a common question:
which aspects of neural activity carry information
about the target behavior, and how can decoders
exploit this information despite variability
within domains and distribution shifts across
domains?

Previous reviews have examined intracortical BMI
systems, decoding algorithms, and engineering
design principles \cite{homer2013sensors,brandman2017human,
	dong2023neural,kao2014information,gu2026generalizable}.
Classifying decoders by model family or application
setting clarifies methodological differences
but does not in itself explain what neural
information decoders may exploit, what variability
they can accommodate, or why their performance
may be limited.

To address these questions, we organize
intracortical BMI decoders by decoding setting
and primary mechanism and analyze them through
two complementary lenses: neural signal separation
and the model--objective--algorithm triad.
The signal-separation lens considers an idealized
additive decomposition of neural observations
into behaviorally relevant and irrelevant components.
Although these components and their underlying
structures are generally unknown, ideal separation
can be defined relative to the target behavior
without presupposing
specific statistical or dynamical structures
of either component.
Specifically, the relevant component should
retain all information in the observations
about the target behavior, whereas the irrelevant
component should carry none.
These ideal conditions provide a common
conceptual reference for examining how decoders
may extract and exploit relevant information
and account for irrelevant variability within
and across domains.
The model--objective--algorithm triad examines
how modeling assumptions, objective functions,
and algorithms for learning, inference, and
adaptation facilitate or limit these processes.
These analyses show, for example, why accurate
modeling of marginal neural distributions
need not yield accurate decoding and why
cross-domain marginal alignment need not
recover the correct neural--behavioral
correspondence.

Characterizing the relevant and irrelevant
components requires empirical investigation
beyond these conceptual analyses.
We therefore propose the
\emph{Separation--Diagnosis--Design (SDD) loop}
as a research roadmap linking such investigations
to decoder development.
The framework introduces empirical separation
criteria informed by the ideal conditions
to guide signal extraction and evaluate
candidate decompositions.
To retain rich neural structures for subsequent
analysis, we advocate using expressive models
without imposing overly
restrictive structural assumptions.
Subsequent diagnosis identifies and
characterizes the statistical and dynamical
structures of the estimated signals and
investigates potential explanatory factors.
For cross-domain decoding, diagnosis further
examines whether and how these structures and
their relationships with behavior change across
domains.
We seek neural models that faithfully account
for the identified structures, favoring simplicity
and interpretability without compromising
explanatory adequacy.
The resulting insights inform the design of
decoder models, objectives, and algorithms.
Evaluations of separation quality and decoding
performance guide iterative refinement of
signal extraction, neural modeling assumptions,
and decoder design.
The SDD loop aims to deepen our understanding
of neural encoding and develop more accurate
and robust BMI decoders.

\textbf{Organization of this review.}
Section~\ref{sec:framework} introduces the decoder
taxonomy and the two analytical lenses.
Section~\ref{sec:within_domain_decoding} reviews
within-domain generative and discriminative decoders.
Section~\ref{sec:cross_domain} examines cross-domain
decoding through domain adaptation and domain
generalization.
Section~\ref{sec:sddloop} presents the SDD loop
roadmap, and Section~\ref{sec:conclusion}
concludes the review.

\begin{figure*}[t]
	\centering
	\includegraphics[scale=0.96]{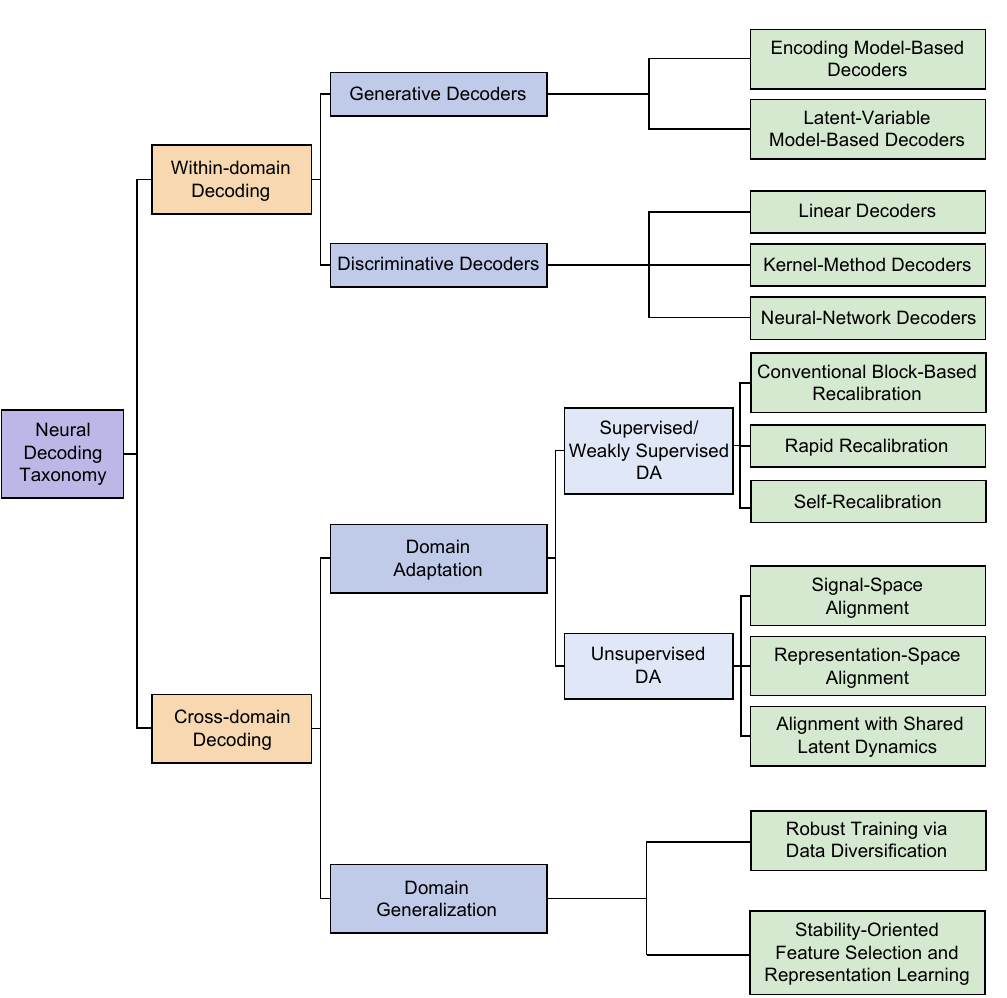}
	\caption{Taxonomy of neural decoding methods for intracortical brain--machine interfaces.}
	\label{fig1}
\end{figure*}

\begin{figure*}[t]
	\centering
	\includegraphics[scale=1]{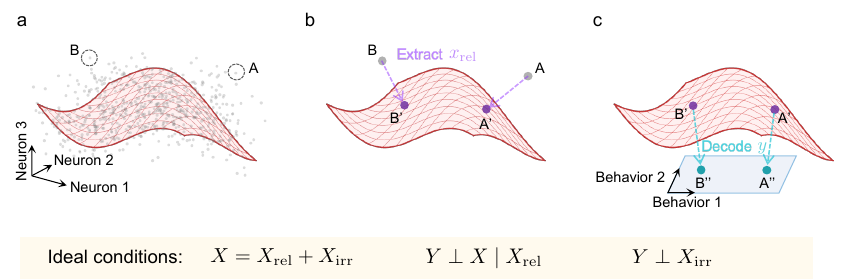}
	
	\caption{
		Conceptual illustration of signal separation
		and behavioral decoding.
		(a) Raw neural observations (gray dots) vary
		around a hypothetical behaviorally relevant
		manifold (red), with A and B highlighting
		two example observations.
		(b) In this illustration, signal separation
		maps raw observations onto the hypothetical
		manifold, yielding behaviorally relevant
		signal estimates (A$'$ and B$'$).
		(c) The extracted signals are used to obtain
		the corresponding behavioral predictions
		(A$''$ and B$''$).
		The ideal conditions specify an additive decomposition
		$\bm{X}=\bm{X}_{\mathrm{rel}}+\bm{X}_{\mathrm{irr}}$,
		behavioral sufficiency
		$\bm{Y}\perp\bm{X}\mid\bm{X}_{\mathrm{rel}}$,
		and irrelevance
		$\bm{Y}\perp\bm{X}_{\mathrm{irr}}$.
	}
	
	\label{fig2}
\end{figure*}

\begin{figure*}[t]
	\centering
	\includegraphics[scale=1]{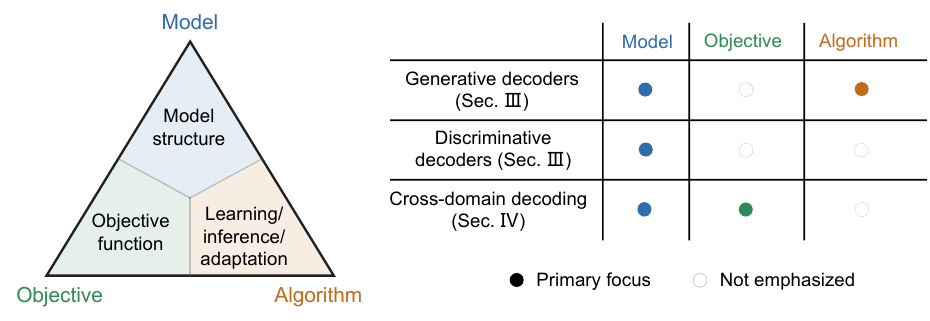}
	\caption{
		The model--objective--algorithm triad for
		analyzing neural decoding methods.
		The left panel illustrates the three elements,
		while the right panel summarizes the analytical
		focus of our review across decoder categories.
		Filled circles indicate elements that receive
		primary emphasis, whereas open circles indicate
		elements that are not emphasized.
	}
	\label{fig3}
\end{figure*}

\section{Decoder Taxonomy and Analytical Lenses}
\label{sec:framework}

This section introduces a taxonomy and two
complementary analytical lenses for reviewing
neural decoding methods.
The taxonomy organizes decoding methods,
while neural signal separation and the
model--objective--algorithm triad examine
what neural information decoders may exploit
and how their designs facilitate or limit
its use.

\textbf{Notation.}
Let $\bm{X}$ and $\bm{Y}$ denote neural
observations and target behavior, respectively,
with lowercase $\bm{x}$ and $\bm{y}$ denoting
their realizations.
Neural observations may comprise spike times,
binned spike counts, or estimated firing rates.
The target behavior may consist of continuous
kinematic variables or discrete behavioral
labels.
A dataset of paired neural and behavioral
trajectories is denoted by
\begin{equation}
	\mathcal D=\bigl\{
	(\bm{x}_{1:T_i}^{(i)},\bm{y}_{1:T_i}^{(i)})
	\bigr\}_{i=1}^{n},
\end{equation}
where $n$ is the number of trajectories and
$T_i$ is the length of trajectory $i$.
We use $P_{\mathrm{train}}$ and
$P_{\mathrm{test}}$ to denote the training
and test neural--behavioral joint distributions,
respectively, and $P_{\mathrm{S}}$ and
$P_{\mathrm{T}}$ to denote the joint distributions
of the source and target domains.
Lowercase $p$ denotes a probability density
or mass function.

\subsection{Decoder Taxonomy}

A neural decoder predicts behavior from
neural observations by estimating a conditional
distribution $p(\bm{y}\mid\bm{x})$ or producing
a point prediction $\hat{\bm{y}}=f(\bm{x})$.
We first distinguish \emph{within-domain}
and \emph{cross-domain} decoding by their
distributional settings, then group methods
within each setting by their primary mechanisms
(Fig.~\ref{fig1}).

\subsubsection{Within-Domain Decoders}

In within-domain decoding, the training
and test neural--behavioral joint distributions
are assumed to be approximately matched:
\begin{equation}
	P_{\mathrm{train}}\approx P_{\mathrm{test}}.
\end{equation}
Within this setting, we distinguish
\emph{generative} and \emph{discriminative}
decoders by their primary modeling and
decoding mechanisms.

\paragraph{Generative decoders.}
Generative decoders explicitly model neural
observations and use the resulting models
for behavioral inference.
We distinguish \emph{encoding model-based}
decoders, which infer behavior using models
of neural responses conditioned on behavioral
variables, from \emph{latent-variable model-based}
decoders, which infer latent neural states
from neural observations and predict behavior
from these states.

\paragraph{Discriminative decoders.}
Discriminative decoders directly learn a
predictive mapping $\hat{\bm{y}}=f_\theta(\bm{x})$
or conditional distribution
$p_\theta(\bm{y}\mid\bm{x})$ without requiring
an explicit model of neural observations.
We broadly group them into linear,
kernel-method, and neural-network decoders.

\subsubsection{Cross-Domain Decoders}

Cross-domain decoding addresses settings in
which the source and target neural--behavioral
joint distributions differ:
\begin{equation}
	P_{\mathrm{S}}\neq P_{\mathrm{T}}.
\end{equation}
We distinguish \emph{domain adaptation} (DA),
which uses target-domain data for model
development or adaptation, from \emph{domain generalization}
(DG), which seeks to generalize to unseen
domains without using target-domain data for
model fitting, selection, or adaptation.
DA methods are further distinguished by the
availability and nature of target-domain
behavioral supervision.

\subsection{First Analytical Lens: Signal Separation}

Neural observations contain both behaviorally
relevant and irrelevant signals.
As illustrated in Fig.~\ref{fig2}, irrelevant
variability can obscure behaviorally relevant
structures, and separating relevant signals
from such variability may facilitate decoding.
However, these components and their underlying
structures are generally unknown.
We therefore specify ideal separation conditions
relative to the target behavior, without
presupposing the specific statistical or
dynamical structures of either component.
These conditions provide a conceptual reference
for examining how existing decoders exploit
relevant information and account for irrelevant
variability.

For vector-valued neural observations, we
consider an additive decomposition,
\begin{equation}
	\bm{X}
	=\bm{X}_{\mathrm{rel}}
	+\bm{X}_{\mathrm{irr}},
\end{equation}
where $\bm{X}_{\mathrm{rel}}$ and
$\bm{X}_{\mathrm{irr}}$ denote the latent
behaviorally relevant and irrelevant
components, respectively, both represented
in the same vector space as $\bm{X}$.
The two components ideally satisfy
\begin{equation}
	\bm{Y}\perp\bm{X}\mid\bm{X}_{\mathrm{rel}},
	\qquad
	\bm{Y}\perp\bm{X}_{\mathrm{irr}}.
\end{equation}
The first condition (sufficiency) states that
$\bm{X}$ provides no additional information
about $\bm{Y}$ given $\bm{X}_{\mathrm{rel}}$,
whereas the second condition (irrelevance)
requires $\bm{X}_{\mathrm{irr}}$ to carry no
information about $\bm{Y}$.
Under the additive decomposition, sufficiency
is equivalent to
$\bm{Y}\perp\bm{X}_{\mathrm{irr}}
\mid\bm{X}_{\mathrm{rel}}$.
This conditional independence does not imply
irrelevance, because $\bm{X}_{\mathrm{irr}}$
may still contain redundant information
about the target behavior.

For within-domain generative decoders,
model-explained neural activity and residual
variability may serve as candidates for the
relevant and irrelevant components, respectively,
to be assessed against the ideal conditions.
For discriminative decoders, this lens examines
how learned predictive mappings exploit relevant
information and limit the influence of irrelevant
variability, even when the two components are
not explicitly separated.
For cross-domain decoding, this lens examines
how methods account for changes in relevant
and irrelevant signals and seek to preserve
or recover neural--behavioral correspondence.

\subsection{Second Analytical Lens:
	The Model--Objective--Algorithm Triad}

The signal-separation lens examines what
neural information decoders may exploit,
whereas the model--objective--algorithm
triad examines how their designs facilitate
or limit the extraction and use of such
information.
We analyze decoding methods through three
interrelated elements: \emph{model},
\emph{objective}, and \emph{algorithm}
(Fig.~\ref{fig3}).

\paragraph{Model.}
The model specifies the family of functions
or probability distributions used to characterize
neural activity, behavior, or their relationships,
together with the underlying structural assumptions.
These choices determine what structures and
relationships a decoder can represent.

\paragraph{Objective.}
The objective specifies the criteria optimized
during model learning and adaptation.
A common formulation of learning and
adaptation problems is
\begin{equation}
	\hat\theta\in\arg\min_{\theta}
	\left\{
	\mathcal L_{\mathrm{data}}(\theta)
	+\sum_j\lambda_j\mathcal R_j(\theta)
	\right\},
\end{equation}
where $\theta$ denotes the parameters to be
optimized and $\mathcal L_{\mathrm{data}}$
may represent negative log-likelihood,
behavioral prediction loss, or neural
reconstruction or prediction loss.
The additional terms $\mathcal R_j$ may
encode regularization, separation, alignment,
or invariance requirements, with weights
$\lambda_j$ controlling their relative
contributions.
Inference may also involve optimization over
latent or behavioral states, as in maximum
a posteriori estimation.

\paragraph{Algorithm.}
The algorithm specifies the procedures used
for parameter learning, latent-state and
behavioral inference, and cross-domain adaptation.
Even with the same model and objective,
differences in optimization and inference
procedures may lead to different estimates
and decoding performance.

We use these complementary lenses in the
following sections to examine the capabilities
and limitations of within-domain and
cross-domain decoding methods.

\begin{figure*}[t]
	\centering
	\includegraphics[scale=1]{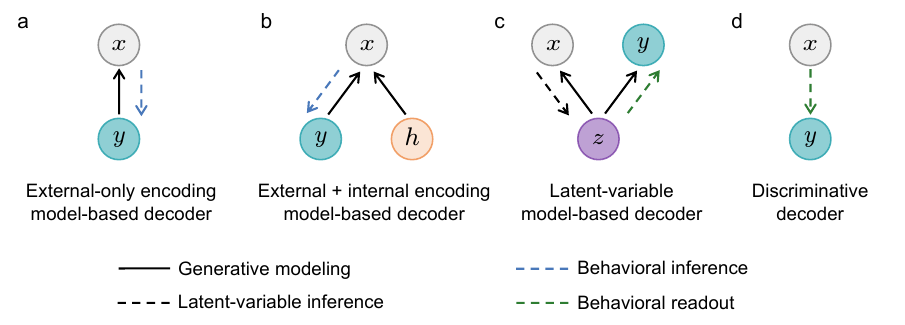}
	\caption{
		Schematic representations of within-domain
		neural decoding approaches.
		Here, $\bm{x}$ denotes neural observations,
		$\bm{y}$ the target behavior, $\bm{h}$
		additional internal variables, and $\bm{z}$
		latent neural states.
		(a) External-only encoding models describe
		$p(\bm{x}\mid\bm{y})$.
		(b) External+internal encoding models
		incorporate additional observed or latent
		variables $\bm{h}$, yielding
		$p(\bm{x}\mid\bm{y},\bm{h})$.
		(c) Latent-variable approaches model neural
		activity through $p(\bm{x}\mid\bm{z})$
		and may additionally model behavior through
		$p(\bm{y}\mid\bm{z})$.
		Behavior is decoded from the inferred
		latent states.
		(d) Discriminative approaches learn
		$p(\bm{y}\mid\bm{x})$ or
		$\hat{\bm{y}}=f(\bm{x})$ directly.
		Only the primary modeling and inference
		relationships are shown, without specifying
		all statistical dependencies among variables.
	}
	\label{fig4}
\end{figure*}

\section{Review of Within-Domain Decoding Methods}
\label{sec:within_domain_decoding}

In within-domain decoding, a central challenge
is to exploit behaviorally relevant information
from neural observations that also contain
irrelevant variability.
Under the additive signal decomposition
introduced in Section~\ref{sec:framework},
the marginal distribution of neural observations
can be expressed as
\begin{equation}
	p(\bm{x})
	=
	\int
	\underbrace{
		p(\bm{x}_{\mathrm{rel}})
	}_{\text{Relevant signal structure}}
	\underbrace{
		p(\bm{x}\mid\bm{x}_{\mathrm{rel}})
	}_{\text{Irrelevant variability}}
	\,d\bm{x}_{\mathrm{rel}},
	\label{eq:nss_generative}
\end{equation}
where $p(\bm{x}_{\mathrm{rel}})$ characterizes
the statistical and dynamical structure of
behaviorally relevant signals, and
$p(\bm{x}\mid\bm{x}_{\mathrm{rel}})$
characterizes the variability associated
with irrelevant signals conditional on the
relevant component.
By Bayes' rule, the posterior distribution
of behaviorally relevant signals is
\begin{equation}
	p(\bm{x}_{\mathrm{rel}}\mid\bm{x})
	=
	\frac{
		p(\bm{x}_{\mathrm{rel}})
		p(\bm{x}\mid\bm{x}_{\mathrm{rel}})
	}{
		p(\bm{x})
	}.
	\label{eq:nss_posterior}
\end{equation}
Under the sufficiency condition
$\bm{Y}\perp\bm{X}\mid\bm{X}_{\mathrm{rel}}$,
the conditional distribution of behavior
given neural observations can be expressed as
\begin{equation}
	p(\bm{y}\mid\bm{x})
	=
	\int
	\underbrace{
		p(\bm{y}\mid\bm{x}_{\mathrm{rel}})
	}_{\text{Behavioral correspondence}}
	\underbrace{
		p(\bm{x}_{\mathrm{rel}}\mid\bm{x})
	}_{\text{Signal separation}}
	\,d\bm{x}_{\mathrm{rel}}.
	\label{eq:nss_decoding}
\end{equation}

These expressions provide a unified
signal-separation perspective on generative
and discriminative decoders.
For generative decoders, accurate modeling
of relevant signal structure and irrelevant
variability can improve the estimation of
$p(\bm{x}_{\mathrm{rel}}\mid\bm{x})$
and thereby support behavioral inference.
Discriminative decoders instead directly
approximate $p(\bm{y}\mid\bm{x})$ in
Eq.~\eqref{eq:nss_decoding} or learn a
corresponding prediction rule without
requiring an explicit generative model
of neural activity.

\subsection{Generative Decoders}
\label{sec:generative_decoders}

Generative models characterize neural
responses conditioned on modeled variables.
From the signal-separation perspective,
model-explained neural activity and the
corresponding residuals may serve as
candidates for the relevant and irrelevant
components, respectively.
The ideal separation conditions constrain
the informational relationships between
the components and the target behavior,
rather than the specific structures they
contain.
Thus, neural activity modeled using
behavioral variables $\bm{y}$, combined
behavioral and internal variables
$(\bm{y},\bm{h})$, or latent neural states
$\bm{z}$ may serve as candidate relevant
signals.
The key questions are whether the modeled
activity retains the behavioral information
in the original observations and whether
the residual activity still carries
information about the target behavior.

We compare encoding model-based and
latent-variable model-based decoders along
two dimensions: modeled neural structure
and observation likelihood family, as
summarized in Table~\ref{tab:generative_taxonomy}.

\subsubsection{Observation Likelihoods}
\label{sec:gen_observation_models}

The observation likelihood specifies the
conditional distribution of neural activity
given the modeled variables.
We distinguish three likelihood families:
Gaussian, count, and point-process models
(Table~\ref{tab:generative_taxonomy}).

Gaussian likelihoods are commonly used to model
continuous-valued neural features, such as
estimated firing rates, and to approximate
the distribution of binned spike counts \cite{wu2006bayesian,santhanam2009factor}:
\begin{equation}
	\bm{X}_t\mid\bm{S}_t=\bm{s}_t
	\sim
	\mathcal N\!\left(
	\bm{\mu}_\theta(\bm{s}_t),
	\bm{\Sigma}_\theta(\bm{s}_t)
	\right),
\end{equation}
where $\bm{s}_t$ denotes the modeled behavioral,
internal, or latent states, $\bm{\mu}_\theta$
specifies the conditional mean, and
$\bm{\Sigma}_\theta$ captures conditional variances
and cross-neuron covariances.

For binned spike counts, the Poisson likelihood
is a common choice \cite{macke2011empirical,wei2024calibrating}:
\begin{equation}
	X_{i,t}\mid\bm{S}_t=\bm{s}_t
	\sim \operatorname{Poisson}(\mu_{i,t}),
	\qquad
	\mu_{i,t}=r_i(\bm{s}_t)\Delta t,
\end{equation}
where $r_i(\bm{s}_t)$ is the firing rate of
neuron $i$, assumed constant within a bin
of width $\Delta t$.
Population likelihoods are often constructed
by assuming conditional independence of
spike counts across neurons given the
modeled variables.
The Poisson distribution has equal conditional
mean and variance.
To relax this mean--variance constraint,
negative-binomial (NB) likelihoods accommodate
overdispersion, whereas Conway--Maxwell--Poisson
(CMP) likelihoods allow both overdispersion
and underdispersion
\cite{ghanbari2019modeling,wei2024calibrating}.

Whereas binned-count models describe spike
counts within time bins, point-process models
retain the timing of individual spikes through
conditional intensities
$\lambda_i(t\mid\bm{s}_t,\mathcal H_t)$,
where $\mathcal H_t$ denotes the spiking history
prior to time $t$
\cite{truccolo2005point,wang2009sequential}.
Let $\mathcal S$ denote the observed spike
trains, with $\{t_{ik}\}_{k=1}^{K_i}$
representing the spike times of neuron $i$
over $[0,T]$.
The population point-process log-likelihood is
\begin{equation}
	\begin{aligned}
		\log p_\theta(\mathcal S\mid\bm{s}_{0:T})
		={}&
		\sum_i\sum_{k=1}^{K_i}
		\log\lambda_i(
		t_{ik}\mid
		\bm{s}_{t_{ik}},
		\mathcal H_{t_{ik}}
		)\\
		&-\sum_i\int_0^T
		\lambda_i(
		t\mid\bm{s}_t,\mathcal H_t
		)\,dt.
	\end{aligned}
\end{equation}
The first term evaluates the conditional
intensities at observed spike times, whereas
the second accounts for the integrated
intensities over the observation interval.

The choice of observation likelihood
constrains the conditional neural statistics
that can be captured.
Gaussian likelihoods cannot account for
asymmetry in conditional distributions or
departures from Gaussian tail behavior,
whereas Poisson count likelihoods cannot
accommodate conditional overdispersion
or underdispersion.
Beyond the choice of distribution family,
the selection of conditioning variables and
the parameterization of the conditional
distribution further determine which neural
structures and statistical dependencies
can be represented.
Inadequate modeling of conditional variability
can therefore compromise behavioral inference,
even when conditional mean responses are
accurately characterized.

\begin{table*}[htbp]
	\centering
	\small
	\renewcommand{\arraystretch}{1.5}
	\caption{Modeled neural structure and observation
		likelihood family in generative decoders.}
	\label{tab:generative_taxonomy}
	
	\sbox{\generativeDiagHeader}{%
		\diagbox[width=5.2cm, height=1.3cm]{%
			\raisebox{1ex}{\makecell{Modeled\\ neural structure}}%
		}{%
			\hspace*{1.2cm}
			\raisebox{1ex}{\makecell{Observation \\likelihood family}}%
		}%
	}
	
	\begin{NiceTabular}{clcccc}
		\toprule
		
		\multicolumn{2}{l}{
			\multirow{2}{*}[-0.2ex]{
				\usebox{\generativeDiagHeader}
			}
		}
		& \multirow{2}{*}[-1.8ex]{\makecell{Gaussian family}}
		& \multicolumn{2}{c}{Count family}
		& \multirow{2}{*}[-1.8ex]{
			\makecell{Point-process\\family}
		} \\
		
		\cmidrule(lr){4-5}
		
		\multicolumn{2}{l}{}
		& & Poisson
		& \makecell{Under- / over-\\dispersion}
		& \\
		
		\midrule
		
		% ==========================================
		% Encoding-based decoders
		% ==========================================
		
		\Block{4-1}{
			\rotatebox[origin=c]{90}{Encoding model-based}
		}
		& \makecell[l]{
			External-only encoding mapping\\
			(without behavioral dynamics)
		}
		& \makecell[c]{
			PVA\cite{georgopoulos1986neuronal}\\
			OLE\cite{salinas1994vector,wang2007motor}\\
			LDA\cite{jorge2020classification}
		}
		& \hide{LNP-Bayes\cite{nichols2013interacting}}
		& CMP/NB-Bayes\cite{ghanbari2019modeling}
		& PP-MLSeq\cite{shanechi2012neural}
		\\
		
		\cmidrule{2-6}
		
		& \makecell[l]{
			External+internal encoding mapping\\
			(without behavioral dynamics)
		}
		& FAcmb\cite{santhanam2009factor}
		& P-GLLVM\cite{wei2024calibrating}
		& NB-GLLVM\cite{wei2024calibrating}
		& \makecell[c]{
			\hide{GIF\cite{pillow2005prediction}}
			GLM-PP\cite{pillow2011model}
		}
		\\
		
		\cmidrule{2-6}
		
		& \makecell[l]{
			External-only encoding mapping\\
			(with behavioral dynamics)
		}
		& \makecell[c]{
			KF\cite{wu2006bayesian}\\
			HMM\cite{kao2016high,pandarinath2017high}
		}
		& \makecell[c]{
			PF\cite{brockwell2004recursive}\\
			MTM\cite{yu2007mixture}
		}
		& \hide{Dynamic-CMP\cite{wei2023dynamic}}
		& \makecell[c]{
			SMC-PP\cite{wang2009sequential}\\
			FC-P-PPF\cite{shanechi2013real}\\
			B-SSM-PP\cite{brown1998statistical}
		}
		\\
		
		\cmidrule{2-6}
		
		& \makecell[l]{
			External+internal encoding mapping\\
			(with behavioral dynamics)
		}
		& \makecell[c]{
			SKF\cite{wu2004modeling}\\
			KFHS\cite{wu2009neural}\\
			TFC-DyEnsemble\cite{qi2025human}
		}
		& GLMHS\cite{lawhern2010population}
		&
		& \makecell[c]{
			GLM-PPF\cite{truccolo2005point}\\
			SSPPF\cite{eden2004dynamic}\\
			\hide{Hybrid-SSM\cite{srinivasan2007general}}
		}
		\\
		
		\midrule
		
		% ==========================================
		% Latent-variable-based decoders
		% ==========================================
		
		\Block{4-1}{
			\rotatebox[origin=c]{90}{Latent-variable model-based}
		}
		& \makecell[l]{
			Temporally unstructured latent priors\\
			\quad + observation mapping
		}
		&
		& d-VAE\cite{li2024revealing}
		\hide{RLVM\cite{whiteway2017revealing}}
		&
		& \hide{PP-Seq\cite{williams2020point}}
		\\
		
		\cmidrule{2-6}
		
		& \makecell[l]{
			Structured parametric latent dynamics\\
			\quad + observation mapping
		}
		& \makecell[c]{
			\hide{HSLDS\cite{petreska2011dynamical}\\}
			NDF\cite{kao2015single},
			PSID\cite{sani2021modeling}\\
			IPSID\cite{vahidi2024modeling}\\
			DFINE\cite{abbaspourazad2024dynamical}
		}
		& \makecell[c]{
			PLDS\cite{macke2011empirical,aghagolzadeh2015inference}\\
			PCF\cite{song2023unsupervised}
		}
		& GCLDS\cite{gao2015high}
		& \hide{L-SSM-PP\cite{smith2003estimating}}
		\\
		
		\cmidrule{2-6}
		
		& \makecell[l]{
			Neural-network latent dynamics\\
			\quad + observation mapping
		}
		& \makecell[c]{
			DPAD\cite{sani2024dissociative}
		}
		& \makecell[c]{
			LFADS\cite{pandarinath2018inferring,keshtkaran2022large}\\
			TNDM\cite{hurwitz2021targeted}
		}
		&
		& PLNDE\cite{kim2021inferring}
		\\
		
		\cmidrule{2-6}
		
		& \makecell[l]{
			GP and empirical trajectory priors\\
			\quad + observation mapping
		}
		& \makecell[c]{
			GPFA\cite{yu2008gaussian}\\
			Causal-GPFA\cite{oby2025dynamical}
		}
		& \makecell[c]{
			P-GPFA\cite{nam2015poisson}\\
			MINT\cite{perkins2025emerging}
		}
		& NB-GPFA\cite{keeley2020efficient}
		& tw-pp-svGPFA\cite{duncker2018temporal}
		\\
		
		\bottomrule
	\end{NiceTabular}
	
	\vspace{2mm}
\end{table*}

\subsubsection{Encoding Model-Based Decoders}
\label{sec:gen_single_neuron}

Encoding model-based decoders use neural
encoding relationships for behavioral inference,
potentially incorporating internal neural
variables and behavioral dynamics.
A representative probabilistic formulation is
\begin{equation}
	p_\theta(\bm{x}_t\mid\bm{y}_t,\bm{h}_t),
	\qquad
	p_\psi(\bm{y}_t\mid\bm{y}_{t-1}),
\end{equation}
where $\bm{y}_t$ denotes the behavioral state,
$\bm{h}_t$ represents additional neural covariates
or latent internal states, and the second
distribution illustrates a first-order Markov
behavioral prior.
The inclusion of internal neural variables
and behavioral dynamics defines two modeling
dimensions, yielding the four encoding-model
categories summarized in
Table~\ref{tab:generative_taxonomy}.
We first examine neural encoding structures
and then discuss behavioral dynamics.

\paragraph{External-only encoding.}
These models characterize neural responses
conditioned on external behavioral variables
(Fig.~\ref{fig4}a).
Developing these models involves identifying
which behavioral variables explain neural
responses and characterizing the corresponding
encoding functions.

Classical studies established approximately
cosine-shaped directional tuning in motor
cortical neurons:
\begin{equation}
	\begin{aligned}
		\mathbb E[X_{i,t}\mid\vartheta_t]
		&=b_i+k_i\cos(\vartheta_t-\vartheta_i^*)\\
		&=b_i+\bm{p}_i^\top
		\bm{u}(\vartheta_t),
	\end{aligned}
\end{equation}
where $b_i$ and $k_i$ denote the baseline
response and modulation amplitude of neuron
$i$, respectively, $\vartheta_i^*$ denotes
its preferred direction,
$\bm{u}(\vartheta)
=(\cos\vartheta,\sin\vartheta)^\top$, and
$\bm{p}_i=k_i(\cos\vartheta_i^*,
\sin\vartheta_i^*)^\top$.
Such tuning relationships have motivated
population vector algorithms (PVA) and
optimal linear estimators (OLE) for
reconstructing movement variables
\cite{georgopoulos1986neuronal,salinas1994vector,
	wang2007motor}.

In addition to movement direction, neural
responses have been modeled as functions
of other kinematic variables, including
movement speed and position
\cite{moran1999motor,wang2007motor}.
Encoding models have also extended beyond
instantaneous kinematics to temporally
structured behavioral variables.
Paninski et al. identified nonlinear tuning
to temporally extended hand trajectories
\cite{paninski2004superlinear}.
Hatsopoulos et al. showed that movement
fragments spanning multiple time points
could explain neural responses more effectively
than instantaneous movement parameters
\cite{hatsopoulos2007encoding}.

Beyond continuous kinematics, encoding models
have also been developed for discrete behavioral
variables.
Shanechi et al. developed point-process encoding
models conditioned on sequences of planned
movement targets, enabling concurrent decoding
of planned targets before movement execution
\cite{shanechi2012neural}.
For discrete behavioral classification, linear
discriminant analysis (LDA) models class-conditional
neural feature distributions as Gaussians with
class-specific means and a shared covariance
matrix and has been used to classify attempted
individual finger movements in humans
\cite{jorge2020classification}.

Classical linear encoding models express
the conditional mean neural response as
a linear function of behavioral variables
\cite{wu2006bayesian}.
Generalized linear models (GLMs) extend
this formulation by relating neural response
means or intensities to linear combinations
of behavioral features through link functions.
For example, a point-process GLM may specify
\begin{equation}
	\log\lambda_i(t)
	=\beta_{i0}
	+\bm{\beta}_i^\top\phi(\bm{y}_t),
\end{equation}
where $\phi(\bm{y}_t)$ may include nonlinear
basis functions and interactions between
behavioral variables.
These transformations, together with link
functions, allow GLM-based and linear--nonlinear
cascade models to capture nonlinear motor
cortical tuning relationships
\cite{paninski2004maximum,shoham2005statistical}.
Quadratic neural tuning has also been
incorporated into nonlinear Kalman-based
decoders \cite{li2009unscented}.

\paragraph{External+internal encoding.}
Beyond behavioral tuning, these models incorporate
internal variables to account for neural structure
and variability not explained by behavioral
variables alone (Fig.~\ref{fig4}b).
These internal variables may be observed
neural covariates or latent states.

The first approach is exemplified by point-process
GLMs, which incorporate self-history and
cross-neuron coupling terms to capture
history-dependent neural responses, including
refractory effects and temporal dependencies
across neurons
\cite{truccolo2005point,pillow2011model}.

The second approach introduces latent internal
variables to capture additional neural structures,
including shared variability and state-dependent
encoding relationships.
Factor-analysis-based decoders (FAcmb) capture
shared variability through additive latent
factors, improving movement-target decoding
\cite{santhanam2009factor}.
Poisson and negative-binomial generalized
linear latent-variable models (GLLVMs)
capture shared variability in spike counts
by incorporating latent factors into the
log conditional mean
\cite{wei2024calibrating}.

Dynamic internal states can further capture
temporal changes in neural activity and
encoding relationships.
Switching Kalman filters (SKF) employ
discrete Markov states to switch among
linear-Gaussian neural observation models
\cite{wu2004modeling}, within a broader
class of hybrid state-space frameworks
\cite{srinivasan2007general}.
Kalman filters with hidden states (KFHS)
augment behavioral states with continuous
latent internal states in linear-Gaussian
state-space models \cite{wu2009neural}.
GLMs with hidden states (GLMHS) incorporate
continuous latent states with linear dynamics
into Poisson GLMs
\cite{lawhern2010population}.
Rather than explicitly modeling state transitions,
TFC-DyEnsemble identifies state-specific encoding
functions through temporal functional clustering
and adaptively weights these models during decoding
\cite{qi2025human}.

\paragraph{Behavioral dynamics.}
Behavioral dynamics complement neural
encoding models by providing temporal
priors for behavioral inference.
For continuous behavioral states, classical
Kalman-filter (KF) decoders assume first-order
linear-Gaussian dynamics:
\begin{equation}
	\bm{Y}_t
	=\bm{A}\bm{Y}_{t-1}+\bm{W}_t,
	\qquad
	\bm{W}_t\sim\mathcal N(0,\bm{Q}),
\end{equation}
where $\bm{A}$ is the state-transition matrix
and $\bm{Q}$ is the process noise covariance
matrix \cite{wu2006bayesian}.
KF-based velocity decoding has enabled
closed-loop cursor control in humans
with tetraplegia \cite{kim2008neural}.
Behavioral dynamics can also be formulated
using velocity random-walk and second-order
models \cite{brockwell2004recursive},
as well as higher-order autoregressive
models \cite{li2009unscented}.

Goal-directed movements motivate more
structured behavioral priors.
The mixture of trajectory models (MTM) approach uses
trajectory-specific dynamical priors to
represent goal-directed movements
\cite{yu2007mixture}.
Optimal feedback control (OFC)-based approaches
incorporate movement goals and feedback
control structure into behavioral dynamics,
enabling joint decoding of movement targets
and trajectories in real-time BMIs
\cite{shanechi2013real}.

For discrete behavioral states, hidden Markov
models (HMMs) characterize behavioral dynamics
through state-transition probabilities and have
supported discrete selection in intracortical
communication BMIs
\cite{kao2016high,pandarinath2017high}.

Encoding models are primarily hypothesis-driven,
with their expressive capabilities constrained
by the choice of encoding variables and the
assumed functional relationships.
Although existing models capture various
aspects of neural encoding, their assumptions
may leave substantial neural structures
unexplained.
From the signal-separation perspective,
the key questions are whether the modeled
activity retains the behavioral information
in the original observations and whether
the unexplained activity still carries
information about the target behavior.

\subsubsection{Latent-Variable Model-Based Decoders}
\label{sec:gen_population}

Latent-variable model-based decoders characterize
shared structure in high-dimensional neural
activity through latent population states
(Fig.~\ref{fig4}c).
A common formulation factorizes the joint
distribution of neural observations and
latent states as
\begin{equation}
	p_\theta(\bm{x}_{1:T},\bm{z}_{1:T})
	=p_\theta(\bm{z}_{1:T})
	\prod_{t=1}^{T}p_\theta(\bm{x}_t\mid\bm{z}_t),
\end{equation}
where $\bm{z}_t$ denotes the latent neural
population state, $p_\theta(\bm{z}_{1:T})$
specifies its statistical or temporal structure,
and $p_\theta(\bm{x}_t\mid\bm{z}_t)$ describes
the neural observation model.
Behavior is decoded from the inferred latent
states, with some approaches incorporating
behavioral information directly into latent
structure learning.
We organize these approaches by their primary
mechanisms for modeling latent structure and
neural population trajectories.

\paragraph{Temporally unstructured latent priors.}
These models capture shared population structure
without explicitly modeling temporal dependencies
among latent states.
A representative formulation assumes a
factorized prior:
\begin{equation}
	p_\theta(\bm{z}_{1:T})
	=\prod_{t=1}^{T}p_\theta(\bm{z}_t).
\end{equation}
Such priors can also be conditioned on
behavioral variables.
The distill-variational autoencoder (d-VAE)
uses a behavior-conditioned latent prior
during learning to extract behaviorally
relevant neural representations without
explicitly modeling latent dynamics
\cite{li2024revealing}.

\paragraph{Structured parametric latent dynamics.}
These models describe the temporal evolution
of latent neural states through structured
state-transition models.
A representative linear-Gaussian transition is
\begin{equation}
	\bm{Z}_t=\bm{A}\bm{Z}_{t-1}+\bm{\Xi}_t,
	\qquad
	\bm{\Xi}_t\sim\mathcal N(0,\bm{Q}),
\end{equation}
where $\bm{A}$ is the state-transition matrix
and $\bm{Q}$ is the process noise covariance
matrix.
The neural dynamical filter (NDF) uses linear
latent population dynamics to constrain
neural-state estimation, improving closed-loop
BMI performance over decoders without explicit
neural dynamics \cite{kao2015single}.
Poisson linear dynamical systems (PLDS)
combine linear-Gaussian latent dynamics with
Poisson spike-count likelihoods
\cite{macke2011empirical}, while generalized
count linear dynamical systems (GCLDS)
use more flexible count distributions to
accommodate under- and overdispersion
\cite{gao2015high}.

Structured latent-state models can also
distinguish different components of neural
dynamics.
Preferential subspace identification (PSID)
partitions latent dynamics into behaviorally
relevant and other components and prioritizes
the identification of the former
\cite{sani2021modeling}.
Input preferential subspace identification
(IPSID) additionally incorporates measured
external inputs to distinguish intrinsic
behaviorally relevant dynamics from other
intrinsic and input-driven dynamics
\cite{vahidi2024modeling}.
Structured latent dynamics can also be combined
with nonlinear neural representations, as in
dynamical flexible inference for nonlinear
embeddings (DFINE), which retains linear
latent dynamics while using nonlinear
manifold mappings
\cite{abbaspourazad2024dynamical}.

\paragraph{Neural-network latent dynamics.}
These models employ neural networks to
represent nonlinear latent-state evolution.
An illustrative transition is
\begin{equation}
	\bm{Z}_t
	=f_\theta(\bm{Z}_{t-1},\bm{U}_t,\bm{\Xi}_t),
\end{equation}
where $f_\theta$ denotes a nonlinear
transition function that may incorporate
inputs $\bm{U}_t$ and process noise
$\bm{\Xi}_t$.
Latent factor analysis via dynamical systems
(LFADS) uses recurrent neural networks
to generate latent population dynamics,
from which firing rates are obtained through
low-dimensional latent factors.
The inferred single-trial firing rates
have improved offline movement kinematic
decoding \cite{pandarinath2018inferring}.
Continuous-time nonlinear latent dynamics
can instead be modeled using neural
ordinary differential equations.
Poisson latent neural differential equations
(PLNDE) combine neural ODE-based dynamics
with Poisson spiking observations
\cite{kim2021inferring}.

Neural-network dynamical models can also
distinguish behaviorally relevant dynamics
from other neural dynamics.
Targeted neural dynamical modeling (TNDM)
learns separate latent components for
behavioral prediction and additional neural
structure, using both components to
reconstruct neural activity
\cite{hurwitz2021targeted}.
Dissociative and prioritized analysis of
dynamics (DPAD) extends prioritized latent
dynamics learning to nonlinear models,
using a recurrent predictor-form architecture
that allows nonlinear neural input mappings,
latent-state updates, and neural and
behavioral readouts
\cite{sani2024dissociative}.

\paragraph{GP and empirical trajectory priors.}
These approaches characterize neural
population trajectories through Gaussian-process
(GP) priors or structural constraints derived
from empirical trajectories, rather than
explicit state-transition functions.
Gaussian-process factor analysis (GPFA)
places a GP prior on each latent dimension:
\begin{equation}
	Z_k(\cdot)\sim\mathcal{GP}
	\left(m_k(\cdot),K_k(\cdot,\cdot)\right),
\end{equation}
where $m_k(t)$ and $K_k(t,t')$ denote the
mean and covariance functions, respectively.
The covariance function specifies temporal
dependencies without requiring an explicit
first-order Markov transition.
GPFA combines these priors with linear-Gaussian
observation models to characterize low-dimensional
neural population trajectories on individual
trials \cite{yu2008gaussian}.

Extensions of GPFA include P-GPFA, which
introduces Poisson spike-count likelihoods
\cite{nam2015poisson}, and NB-GPFA, which
incorporates negative-binomial likelihoods
to model overdispersed spike counts
\cite{keeley2020efficient}.
Signal-noise Poisson-spiking GPFA (SNP-GPFA)
separately models stimulus-related latent
structure and trial-specific variability
\cite{keeley2020identifying}.
Time-warped point-process sparse variational
GPFA (tw-pp-svGPFA) incorporates point-process
observation models and temporal warping to
account for trial-to-trial differences in
the temporal progression of neural trajectories
\cite{duncker2018temporal}.

Neural population trajectories can also be
modeled directly from empirical observations.
The mesh of idealized neural trajectories
(MINT) approximates the neural manifold
using a library of empirical neural
trajectories and interpolations between
them, with corresponding behavioral trajectories
providing neural--behavioral mappings.
This empirical trajectory-based approach
has achieved competitive behavioral decoding
performance in offline evaluations
\cite{perkins2025emerging}.

Latent-variable models provide flexible
ways to characterize neural structures
beyond those specified by explicit encoding
hypotheses.
Their ability to recover these structures
nevertheless depends on modeling assumptions,
including latent dimensionality, state-transition
structures, and distributional or temporal
priors.
While appropriate assumptions can facilitate
neural structure estimation, overly restrictive
assumptions may prevent the recovery of
structures informative about the target
behavior.
Whether the structures captured by these
models are behaviorally relevant also
depends on how the models are learned.

\subsubsection{Model Learning and Behavioral Inference}
\label{sec:gen_objectives_inference}

\paragraph{Model learning.}
For encoding model-based decoders, model
learning involves estimating the parameters
of neural encoding models and, when included,
behavioral dynamics models.
Learning strategies for encoding models
depend on whether they contain unobserved
internal variables.
When all encoding covariates are observed,
a common conditional maximum-likelihood
objective for discrete-time models is
\begin{equation}
	\hat{\theta}
	\in\arg\max_\theta
	\sum_{t=1}^{T}
	\log p_\theta(\bm{x}_t\mid\bm{y}_t,\bm{h}_t),
\end{equation}
where $\bm{h}_t$ denotes the observed internal
encoding covariates, and the conditional
observation structure is assumed to permit
this temporal factorization.
Linear-Gaussian encoding models often admit
least-squares estimation of their mean parameters
\cite{wu2006bayesian,kim2008neural},
whereas count-based and point-process models
commonly require numerical likelihood optimization
\cite{paninski2004maximum}.

When encoding models include unobserved internal
variables, model parameters can be estimated
by maximizing the marginal conditional likelihood:
\begin{equation}
	\hat{\theta}
	\in\arg\max_\theta
	\log\int
	p_\theta(\bm{x}_{1:T},\bm{h}_{1:T}
	\mid\bm{y}_{1:T})
	\,d\bm{h}_{1:T}.
\end{equation}
For discrete internal states, integration is
replaced by summation.
Expectation-maximization (EM) provides a common
algorithm for maximizing such marginal likelihoods
\cite{santhanam2009factor,wu2004modeling}.
When posterior inference in the E-step is
intractable, EM can be combined with approximate
inference, as in GLMs with hidden states
(GLMHS) \cite{lawhern2010population}.
An alternative to marginal likelihood maximization
is to jointly estimate model parameters and
latent states.
For example, static GLLVMs employ alternating
coordinate descent for joint maximum a
posteriori (MAP) estimation
\cite{wei2024calibrating}.

When behavioral dynamics are independently
parameterized and depend only on behavioral
states, their parameters can be estimated
from observed behavioral trajectories
\cite{wu2006bayesian,yu2007mixture}.
When behavioral and latent internal dynamics
are coupled, a natural learning objective
is to maximize the joint marginal likelihood
of neural and behavioral observations:
\begin{equation}
	(\hat{\theta},\hat{\psi})
	\in\arg\max_{\theta,\psi}
	\log\int
	p_{\theta,\psi}(
	\bm{x}_{1:T},\bm{y}_{1:T},\bm{h}_{1:T})
	\,d\bm{h}_{1:T}.
\end{equation}
Such models can also be learned using EM
or approximate EM, with posterior inference
over the unobserved internal states conditioned
on both neural and behavioral observations \cite{wu2009neural,lawhern2010population}.

For latent-variable model-based decoders,
learning strategies can be distinguished
according to whether behavioral information
is incorporated into latent structure learning.
In neural-only learning, a common objective
is to maximize the marginal neural likelihood:
\begin{equation}
	\hat{\theta}
	\in\arg\max_\theta
	\log\int
	p_\theta(\bm{x}_{1:T},\bm{z}_{1:T})
	\,d\bm{z}_{1:T}.
\end{equation}
Likelihood-based learning approaches include
EM \cite{kao2015single,yu2008gaussian},
approximate EM with a Laplace-approximated
E-step \cite{macke2011empirical}, and
variational methods that optimize a lower
bound on the marginal log-likelihood
\cite{pandarinath2018inferring,
	duncker2018temporal,kim2021inferring}.

Beyond likelihood-based learning, latent
dynamics can be identified from neural
statistics through spectral and moment-based
methods \cite{buesing2012spectral}.
Latent structures can also be learned by
optimizing neural prediction, as in
unsupervised DFINE
\cite{abbaspourazad2024dynamical}.
After neural-only latent structure learning,
a separate behavioral readout can be trained
using inferred latent states and paired
behavioral observations
\cite{kao2015single,makin2018superior}.

Behavior-informed approaches incorporate
behavioral information into latent structure
learning, for example, through behavior-conditioned
priors or joint neural and behavioral modeling
objectives
\cite{li2024revealing,hurwitz2021targeted,
	abbaspourazad2024dynamical}.
Prioritized learning strategies further
seek to identify behaviorally relevant
dynamics before accounting for additional
neural dynamics
\cite{sani2021modeling,
	sani2024dissociative}.

From the signal-separation perspective,
neural-only learning may capture structures
of both behaviorally relevant and irrelevant
signals without explicitly assessing their
behavioral relevance.
Behavior-informed learning can guide the
extraction of behaviorally relevant information,
with its effectiveness depending on how well
the model captures behaviorally relevant
neural structures and how effectively the
learning strategy exploits behavioral information.

\paragraph{Behavioral inference.}
Encoding model-based decoders infer behavioral
states from neural observations using learned
encoding relationships, whereas latent-variable
model-based decoders typically infer latent
neural states and map them to behavior.

For encoding model-based decoders,
suitable linear encoding relationships
allow direct behavioral reconstruction
through population vector algorithms
or optimal linear estimators
\cite{georgopoulos1986neuronal,salinas1994vector,
	wang2007motor}.
Probabilistic encoding models support
maximum-likelihood (ML) estimation and
Bayesian inference, both of which rely
on the neural likelihood.

Observed internal covariates enter the neural
likelihood directly, whereas unobserved internal
variables can be marginalized:
\begin{equation}
	p_\theta(\bm{x}_t\mid\bm{y}_t)
	=
	\int
	p_\theta(\bm{x}_t\mid\bm{y}_t,\bm{h}_t)
	p_\theta(\bm{h}_t\mid\bm{y}_t)
	\,d\bm{h}_t.
\end{equation}
This marginalization may be analytical for
suitable Gaussian models
\cite{santhanam2009factor}
or require numerical approximations for
more complex observation models
\cite{wei2024calibrating}.

ML estimation maximizes the neural likelihood
with respect to the behavioral variables.
Bayesian inference additionally incorporates
a behavioral prior.
When inference uses only the current neural
observation, the behavioral posterior is
given by
\begin{equation}
	p_\theta(\bm{y}_t\mid\bm{x}_t)
	\propto
	p_\theta(\bm{x}_t\mid\bm{y}_t)
	p(\bm{y}_t).
\end{equation}
Bayesian point estimates include maximum
a posteriori (MAP) and posterior-mean
estimates.
When closed-form solutions are unavailable,
ML and MAP estimates can be computed through
numerical optimization, while sampling-based
methods such as Markov chain Monte Carlo (MCMC)
approximate posterior distributions with samples,
from which posterior means and covariances can
be estimated \cite{ahmadian2011efficient}.

When behavioral dynamics are modeled,
recursive Bayesian filtering combines
the neural likelihood with the predictive
behavioral prior.
For a behavioral state-transition model
$p_\psi(\bm{y}_t\mid\bm{y}_{t-1})$ in which
the current behavioral state is conditionally
independent of past neural observations
given the preceding behavioral state,
the filtering recursion is
\begin{equation}
	\begin{aligned}
		&p_{\theta,\psi}(\bm{y}_t\mid\bm{x}_{1:t})\\
		&\quad\propto
		p_{\theta,\psi}(
		\bm{x}_t\mid\bm{y}_t,\bm{x}_{1:t-1})\\
		&\qquad\times\int
		p_\psi(\bm{y}_t\mid\bm{y}_{t-1})
		p_{\theta,\psi}(
		\bm{y}_{t-1}\mid\bm{x}_{1:t-1})
		\,d\bm{y}_{t-1}.
	\end{aligned}
\end{equation}

The neural likelihood
$p_{\theta,\psi}(\bm{x}_t\mid
\bm{y}_t,\bm{x}_{1:t-1})$
reduces to $p_\theta(\bm{x}_t\mid\bm{y}_t)$
or $p_\theta(\bm{x}_t\mid\bm{y}_t,\bm{h}_t)$
when neural observations depend only on the
current behavioral state or additionally on
observed neural-history covariates, respectively.
For unobserved internal states, the likelihood
reduces to the marginal likelihood
$p_\theta(\bm{x}_t\mid\bm{y}_t)$ introduced above
if the observation model depends only on the
current behavioral and internal states and
the internal state is conditionally independent
of past neural observations given the current
behavioral state.

In contrast, models with dynamic latent
internal states generally require recursive
inference over both behavioral and internal
states.
Under a first-order joint state-transition
model, with neural observations conditioned
on the current joint state and past neural
observations, the filtering recursion becomes
\begin{equation}
	\begin{aligned}
		&p_{\theta,\psi}(
		\bm{y}_t,\bm{h}_t\mid\bm{x}_{1:t})\\
		&\quad\propto
		p_\theta(
		\bm{x}_t\mid\bm{y}_t,\bm{h}_t,
		\bm{x}_{1:t-1})\\
		&\qquad\times\iint
		p_{\theta,\psi}(
		\bm{y}_t,\bm{h}_t\mid
		\bm{y}_{t-1},\bm{h}_{t-1})\\
		&\qquad\quad\times
		p_{\theta,\psi}(
		\bm{y}_{t-1},\bm{h}_{t-1}
		\mid\bm{x}_{1:t-1})
		\,d\bm{y}_{t-1}\,d\bm{h}_{t-1}.
	\end{aligned}
\end{equation}
The behavioral posterior is then obtained
by marginalizing the internal states:
\begin{equation}
	p_{\theta,\psi}(\bm{y}_t\mid\bm{x}_{1:t})
	=
	\int
	p_{\theta,\psi}(
	\bm{y}_t,\bm{h}_t\mid\bm{x}_{1:t})
	\,d\bm{h}_t.
\end{equation}
Representative implementations include
switching Kalman filtering with discrete
internal states \cite{wu2004modeling}
and point-process filtering with continuous
internal states \cite{lawhern2010population}.

The choice of filtering algorithm depends
on the state space, state-transition model,
and observation likelihood.
Linear-Gaussian state-space models admit
exact Kalman filtering \cite{wu2006bayesian},
whereas nonlinear or non-Gaussian models
may require approximate methods such as
unscented Kalman filtering
\cite{li2009unscented}
or particle filtering (sequential Monte Carlo)
\cite{brockwell2004recursive,wang2009sequential}.
Point-process filtering supports sequential
inference from spike-event observations
\cite{smith2003estimating}.
For discrete state variables, integration
is replaced by summation, as in HMM-based
decoders \cite{pandarinath2017high}.

For latent-variable model-based decoders,
a common inference strategy is to estimate
latent neural states from neural observations
and subsequently map these estimates to behavior:
\begin{equation}
	\hat{\bm{z}}_t
	=\mathcal I_\theta(\bm{x}_{\mathcal O_t}),
	\qquad
	\hat{\bm{y}}_t
	=r_\psi(\hat{\bm{z}}_t),
\end{equation}
where $\mathcal I_\theta$ denotes a latent-state
estimator, $r_\psi$ denotes the behavioral
readout, and $\mathcal O_t$ indexes the
neural observations used for inference,
restricted to current and past observations
in causal decoding.

One approach to latent-state estimation
is to compute or approximate the latent
posterior under the learned probabilistic
model for each observed neural sequence.
Analytically tractable approaches include
Kalman filtering in linear-Gaussian models
\cite{kao2015single,sani2021modeling}
and Gaussian-process posterior inference
under linear-Gaussian observation models
\cite{yu2008gaussian}.
More complex models may require approximate
methods such as Laplace approximation
\cite{macke2011empirical},
Poisson cubature filtering
\cite{song2023unsupervised}, or non-amortized
variational inference, which optimizes
observation-specific variational parameters
\cite{gao2015high,duncker2018temporal}.

Latent-state estimation can also be performed
using inference mappings learned during
model training.
Amortized variational inference learns
mappings from neural observations to
approximate latent posterior distributions,
avoiding observation-specific optimization
of variational parameters
\cite{pandarinath2018inferring,hurwitz2021targeted,
	li2024revealing}.
Recurrent state-update networks learn
mappings that recursively estimate latent
states from neural observations
\cite{sani2024dissociative}.
Learned mappings can also be combined
with model-based inference, as in
DFINE \cite{abbaspourazad2024dynamical}.

\subsection{Discriminative Decoders}
\label{sec:discriminative_decoders}

Discriminative decoders directly learn
predictive mappings
\begin{equation}
	\hat{\bm{y}}_t=f_\theta(\bm{x}_{\mathcal O_t}),
	\label{eq:disc_mapping}
\end{equation}
or conditional distributions
$p_\theta(\bm{y}_t\mid\bm{x}_{\mathcal O_t})$
(Fig.~\ref{fig4}d).
From the signal-separation perspective,
these methods typically combine information
extraction and behavioral prediction within
a learned predictive mapping.

We organize discriminative decoders by
how these mappings are parameterized:
linear, kernel-method, and neural-network
decoders.

\subsubsection{Linear Decoders}
\label{sec:disc_linear}

Linear decoders have been widely used
in real-time intracortical BMI control
\cite{wessberg2000real,serruya2002instant,
	carmena2003learning}.
For continuous behavioral variables, they
reconstruct behavior through weighted
combinations of neural features, optionally
incorporating neural histories as in Wiener
filters:
\begin{equation}
	\hat{\bm{y}}_t=
	\sum_{\tau=0}^{L}
	\bm{W}_\tau\bm{x}_{t-\tau}+\bm{b},
	\label{eq:disc_wiener}
\end{equation}
where $L=0$ corresponds to single-time-step
linear regression.
For linear regression with an intercept
and nonsingular input covariance,
minimizing the population mean-squared
error gives
\begin{equation}
	\bm{W}^*
	=\bm{\Sigma}_{yx}\bm{\Sigma}_{xx}^{-1},
	\label{eq:disc_ols}
\end{equation}
where $\bm{\Sigma}_{ab}
=\operatorname{Cov}(\bm{A},\bm{B})$,
$\bm{x}$ denotes the concatenated neural
history when applicable, and $\bm{W}$
collects the corresponding weight matrices.

From the signal-separation perspective,
the ideal irrelevance condition implies
$\bm{\Sigma}_{yx}
=\bm{\Sigma}_{yx_{\mathrm{rel}}}$.
Irrelevant signals can nevertheless affect
the covariance of neural observations.
If behaviorally relevant and irrelevant
signals are additionally assumed to be
uncorrelated, Eq.~\eqref{eq:disc_ols} becomes
\begin{equation}
	\bm{W}^*
	=\bm{\Sigma}_{yx_{\mathrm{rel}}}
	\left(
	\bm{\Sigma}_{x_{\mathrm{rel}}x_{\mathrm{rel}}}
	+\bm{\Sigma}_{x_{\mathrm{irr}}x_{\mathrm{irr}}}
	\right)^{-1}.
	\label{eq:disc_ols_nss}
\end{equation}
Thus, behaviorally irrelevant signals affect
optimal linear decoding through their covariance
despite contributing no neural--behavioral
cross-covariance.
Under these assumptions, for scalar neural
and behavioral variables,
\begin{equation}
	R_x^2
	=
	R_{\mathrm{rel}}^2
	\frac{\mathrm{SNR}}{1+\mathrm{SNR}},
\end{equation}
where $R_x^2$ and $R_{\mathrm{rel}}^2$
denote the coefficients of determination
of optimal linear decoders using the
original and relevant signals, respectively,
and $\mathrm{SNR}=\sigma_{\mathrm{rel}}^2/
\sigma_{\mathrm{irr}}^2$ is the ratio of
relevant to irrelevant signal variance.
This comparison illustrates the impact of
irrelevant variability on linear decoding,
assuming access to the underlying relevant
component.
In the multivariate case, the impact of
irrelevant variability depends not only on
its magnitude but also on its covariance
structure relative to behaviorally informative
directions.

For discrete behavioral variables,
logistic regression models class probabilities
through a linear predictor:
\begin{equation}
	p_\theta(y_t=1\mid\bm{x}_t)
	=\sigma(\bm{w}^\top\bm{x}_t+b),
	\label{eq:disc_logistic}
\end{equation}
where $\sigma(\cdot)$ is the sigmoid function,
with a softmax extension for multiple classes.
Logistic regression typically minimizes
cross-entropy and has been used for online
click decoding in intracortical BMI systems
\cite{singer2025speech}.
Linear support vector machines (SVMs)
instead learn linear decision functions
through margin-based optimization.

\subsubsection{Kernel-Method Decoders}
\label{sec:disc_kernel}

Kernel methods enable nonlinear prediction
through kernel-induced feature spaces.
For common regularized kernel predictors,
including kernel regression and kernel SVMs,
a scalar-output learning problem takes
the form
\begin{equation}
	(\hat f,\hat b)\in
	\arg\min_{f\in\mathcal H_k,b\in\mathbb R}
	\left[
	\frac{1}{M}\sum_{i=1}^{M}
	\ell(y_i,f(\bm{x}_i)+b)
	+\lambda\|f\|_{\mathcal H_k}^{2}
	\right],
	\label{eq:disc_kernel_obj}
\end{equation}
where $M$ is the number of training samples,
$\ell$ denotes the prediction loss,
$\mathcal H_k$ is the reproducing kernel
Hilbert space (RKHS) associated with kernel
$k$, and $\lambda$ controls the strength
of regularization.
By the representer theorem
\cite{scholkopf2001learning}, an optimal
function can be expressed as
\begin{equation}
	\hat f(\bm{x})=
	\sum_{i=1}^{M}
	\alpha_i k(\bm{x},\bm{x}_i),
	\label{eq:disc_kernel}
\end{equation}
with decision or regression function
$\hat f(\bm{x})+\hat b$.
For a fixed kernel, the similarity structure
is prescribed, while the predictive coefficients
and intercept are learned from data.

Early decoding studies developed
spike-train-specific kernels for predicting
movement kinematics
\cite{shpigelman2005spikernels}
and combined kernel methods with
behavioral dynamics
\cite{shpigelman2004temporal,shpigelman2008kernel}.
For discrete decoding, RBF-kernel SVMs
have been used for closed-loop directional
control \cite{olson2005closed}.
Gaussian-process regression has been combined
with discriminative Kalman filtering for
sequential behavioral inference, supporting
rapid calibration and closed-loop cursor
control in human intracortical BMIs
\cite{brandman2018rapid,brandman2018robust}.

From the signal-separation perspective,
fixed-kernel performance depends on whether
the prescribed similarity structure captures
behaviorally informative relationships without
being dominated by irrelevant variability.
Kernel regression theory relates generalization
to the representation of the target function
in the kernel eigenbasis and the associated
eigenvalue spectrum \cite{canatar2021spectral}.
Irrelevant input variation can also limit
the generalization of fixed-kernel methods
under high-dimensional data models
\cite{ghorbani2020neural}.
These considerations motivate designing
kernels or learning representations that
reduce the influence of irrelevant variability.
For example, Siamese representation learning
has been combined with kernel regression
under kinematic supervision, improving
decoding robustness under limited-data
and missing-channel conditions
\cite{li2021robust}.

\subsubsection{Neural-Network Decoders}
\label{sec:disc_neural}

Neural-network decoders can jointly learn
nonlinear feature representations and behavioral
readouts,
\begin{equation}
	\hat{\bm{y}}_t=
	g_\psi\!\left(
	\phi_\omega(\bm{x}_{\mathcal O_t})
	\right),
	\label{eq:disc_nn}
\end{equation}
where $\phi_\omega$ is a trainable feature
mapping and $g_\psi$ is the behavioral readout.
Theoretical analyses under specific data
models show how feature learning can
improve prediction in the presence of
irrelevant input variation
\cite{shi2022theoretical,karp2021local}.
The features learned by neural networks
depend on data structure, architectural
inductive biases, training objectives,
and optimization.
Different network architectures favor
the learning of different neural structures.
Their effectiveness in decoding depends in
part on how well their inductive biases
match the structures of behaviorally
relevant and irrelevant signals.

\paragraph{Feedforward and convolutional neural networks.}
Multilayer perceptrons (MLPs) parameterize
nonlinear neural--behavioral mappings through
fully connected layers, whereas temporal
convolutional neural networks (CNNs) employ
shared filters to capture local temporal
patterns in neural activity.
Feedforward architectures combining temporal
convolutional and fully connected layers
have been employed for real-time intracortical
finger control
\cite{willsey2022real,temmar2025investigating}.

\paragraph{Recurrent neural networks (RNNs).}
RNNs integrate neural history through recurrent
hidden-state updates:
\begin{equation}
	\bm{h}_t=
	\Phi_\theta(\bm{h}_{t-1},\bm{x}_t),
	\qquad
	\hat{\bm{y}}_t=\Psi_\theta(\bm{h}_t).
	\label{eq:disc_rnn}
\end{equation}
RNN-based decoders have supported closed-loop
intracortical cursor control
\cite{sussillo2012recurrent,hosman2023months},
handwriting and speech communication
\cite{willett2021high,willett2023high},
and simultaneous bimanual control
\cite{deo2024brain}.

\paragraph{Transformers.}
Transformers model interactions among neural
tokens using input-dependent attention weights:
\begin{equation}
	\operatorname{Attention}(\bm{Q},\bm{K},\bm{V})
	=\operatorname{softmax}\left(
	\frac{\bm{Q}\bm{K}^\top}{\sqrt{d_k}}
	\right)\bm{V},
	\label{eq:disc_attention}
\end{equation}
where $\bm{Q}$, $\bm{K}$, and $\bm{V}$ denote
query, key, and value representations,
and $d_k$ is the key dimension.
Key architectural choices concern how neural
observations are tokenized and how temporal
and cross-neuron dependencies are modeled.

Population-level tokenization represents
neural activity at each time step as a single
token, as in NDT, or divides the population
into channel groups, as in NDT2 and NDT3
\cite{ye2021representation,ye2023neural,
	yegeneralist}.
Other architectures explicitly organize
neural information along temporal and
neuronal dimensions.
STNDT models dependencies across both
dimensions \cite{le2022stndt}, while EIT
constructs neuron-specific temporal
representations before modeling
population-level interactions
\cite{liu2022seeing}.

Event-level tokenization represents individual
spikes using neuron identities and timestamps,
as in POYO, which employs cross-attention
to aggregate neural information
\cite{azabou2023unified}.
POSSM combines spike-event tokenization and
cross-attention with a recurrent state-space
backbone \cite{ryoogeneralizable}.
Architectural choices can also address changes
in neural population composition, as in SPINT,
which incorporates permutation-invariant
population representations and context-dependent
neural identity embeddings
\cite{lespint}.

Beyond architectural choices, training
objectives influence which neural structures
are learned.
Neural-only representation learning commonly
uses masked activity prediction to capture
neural structure for subsequent behavioral
decoding, as in NDT and STNDT
\cite{ye2021representation,le2022stndt},
with MtM incorporating multiple neural
masking schemes \cite{zhang2024towards}.
Behavior-supervised approaches directly
optimize behavioral prediction, as in EIT
and POYO
\cite{liu2022seeing,azabou2023unified}.
Neural representation learning can also be
combined with behavioral supervision through
pretraining and subsequent fine-tuning, as
in NDT2 \cite{ye2023neural}.
Alternatively, neural and behavioral prediction
can be optimized jointly, as in NDT3
\cite{yegeneralist}.
Multimodal masking, as employed in NEDS,
provides a further mechanism for learning
both within-modality and cross-modality
relationships \cite{zhang2025neural}.

Transformer-based decoders have been
pretrained on large-scale datasets spanning
multiple sessions, subjects, and tasks,
and subsequently fine-tuned for downstream
decoding tasks
\cite{ye2023neural,yegeneralist}.
These approaches seek to improve decoding
in individual recording domains by exploiting
neural information from broader datasets.

From the signal-separation perspective,
neural-prediction objectives emphasize
statistically predictable neural structures,
which may include behaviorally irrelevant
variability.
Behavioral supervision instead guides
feature learning toward the target behavior.
The relative contributions of these objectives
to decoding depend on how well the learned
representations capture behaviorally
relevant information.

\subsection{Synthesis and Implications}
\label{subsec:within_domain_synthesis}

Generative and discriminative decoders
offer complementary ways to exploit neural
information.
Generative approaches can benefit from
explicit structural assumptions that
provide insights into neural activity
and improve data efficiency, whereas
model misspecification can limit decoding
performance.
Discriminative approaches allow flexible
learning of predictive mappings, but
extracting behaviorally relevant information
in the presence of irrelevant variability
can be challenging, particularly with
limited training data.
Despite their different modeling and learning
strategies, both approaches are subject to
the same Bayes-optimal performance limit given
the same observations and loss function.

A fundamental difficulty in evaluating
generative models is that the underlying
behaviorally relevant and irrelevant signals
are generally unknown.
Although existing models impose different
assumptions on neural encoding, latent
structure, and conditional variability,
it remains unclear to what extent these
assumptions allow models to capture
behaviorally relevant structures, what relevant
information is overlooked, and how well
irrelevant variability is characterized.

This difficulty is particularly important
for latent-variable models whose learning
objectives emphasize neural structure
rather than behavioral prediction.
As indicated by Eqs.~\eqref{eq:nss_generative}
and \eqref{eq:nss_posterior}, different
signal decompositions may yield the same
marginal neural distribution while inducing
different signal-separation posteriors.
The marginal neural distribution alone
also does not determine the behavioral
correspondence in Eq.~\eqref{eq:nss_decoding}.
Accurate modeling of the marginal neural
distribution therefore need not yield
accurate behavioral decoding.
Conversely, errors in modeling the marginal
neural distribution need not impair decoding
if they do not compromise the estimation of
the conditional distribution of behavior
given neural observations.
Behavior-informed learning objectives and
appropriate structural constraints can help
guide the extraction of behaviorally relevant
information.

Even with suitable models and learning
objectives, inaccurate parameter estimation
and approximate inference can limit the
utilization of behaviorally relevant
information.
The observed performance of generative
decoders therefore reflects not only their
modeling assumptions and learning objectives
but also the effectiveness of their learning
and inference algorithms.
Assessing the potential of generative
approaches calls for investigating more
adequate models, better aligned learning
objectives, and more accurate learning and
inference algorithms.

Recent Transformer-based models have expanded
model capacity and training-data scale
\cite{ye2023neural,yegeneralist}, raising
the question of when such scaling improves
behavioral decoding.
From the signal-separation perspective,
the benefits of scaling depend on whether
additional model capacity and training data
facilitate the extraction and utilization of
behaviorally relevant information.
Depending on the learning objective, additional
model capacity may be devoted to modeling
behaviorally irrelevant neural structures.
Moreover, when additional training data come
from different recording domains, shifts
in neural--behavioral relationships may limit
their benefits for target-domain decoding.
Effective scaling therefore depends on
learning objectives that promote the
utilization of behaviorally relevant
information and training strategies that
account for cross-domain changes in
neural--behavioral relationships.

Assessing the contributions of these modeling
and learning choices requires comparisons
under matched evaluation conditions\cite{glaser2020machine}.
The Neural Latents Benchmark (NLB) provides
standardized evaluations of neural population
modeling and downstream behavioral decoding
\cite{pei2021neural}.
However, it is primarily designed to evaluate
neural population models.
Broader comparisons across decoding methods
under common evaluation conditions are needed.
Fair comparisons require controlling
differences in data partitions, neural
preprocessing, input information (including
temporal context), training-data volumes,
evaluation metrics, and model selection
protocols.
Controlled experiments and ablations can
further isolate the contributions of model
structure, objectives, and learning and
inference algorithms.
Evaluations under matched observation
conditions with relaxed real-time
computational constraints can help assess
the attainable performance of different
decoding approaches.
For practical BMI applications, closed-loop
evaluations are also important, as offline
decoding performance does not necessarily
reflect online control performance\cite{chase2009bias}.

Decoding performance alone provides limited
insight into which behaviorally relevant
neural structures are exploited or overlooked
and how behaviorally irrelevant variability
affects learning and inference.
Empirical signal-separation analyses can
help characterize these structures and
identify limitations in existing modeling
assumptions, objectives, and algorithms, thereby guiding more
targeted decoder improvements.

Generative and discriminative approaches can
provide complementary insights for such
diagnosis and design.
Insights from generative modeling into
behaviorally relevant structures and irrelevant
variability can inform the design of inductive
biases and learning objectives for discriminative
decoders.
Conversely, analyses of high-performing
discriminative decoders may reveal
behaviorally relevant structures not
adequately captured by existing generative
models.

\begin{figure*}[t]
	\centering
	\includegraphics[scale=1]{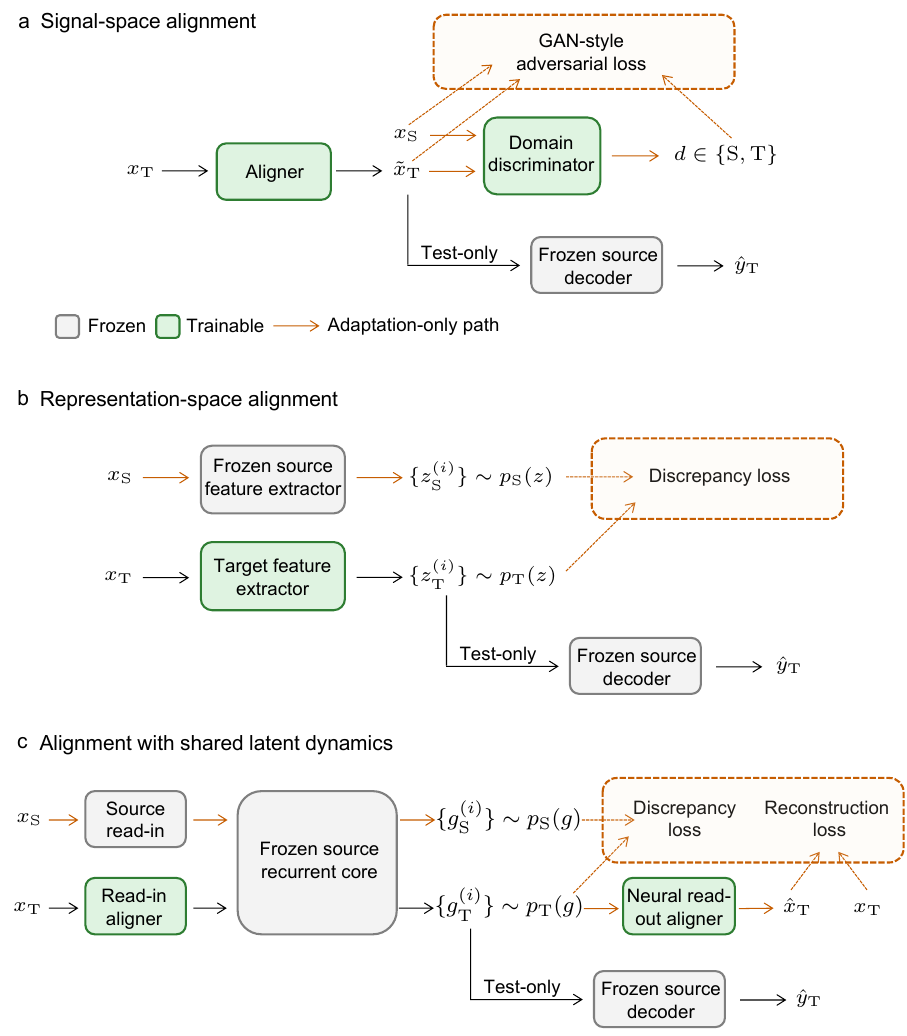}
	\caption{
		Schematic illustrations of representative
		implementations of three domain-adaptation
		strategies: (a) signal-space alignment,
		(b) representation-space alignment, and
		(c) alignment with shared latent dynamics.
		Gray and green denote frozen and trainable
		modules during target-domain adaptation,
		respectively.
		Orange arrows denote adaptation-only paths,
		while black arrows denote paths used during
		both adaptation and testing unless otherwise
		indicated.
	}
	\label{fig5}
\end{figure*}
\section{Review of Cross-Domain Decoding Methods}
\label{sec:cross_domain}

The approximate match between training and test
joint distributions assumed in within-domain
decoding may break down during long-term
BMI use.
Electrode motion, changes in recorded units,
and physiological variability may induce
distribution shifts across recording sessions
\cite{perge2013intra,hahn2026performance}.
During closed-loop BMI use, neural representations
may also change through user learning and
decoder adaptation
\cite{ganguly2009emergence,orsborn2014closed}.
These changes can compromise the performance
of previously trained decoders.
Cross-domain decoding therefore aims to maintain
accurate behavioral prediction across recording
conditions.

Under the sufficiency condition in each
domain, the signal-separation formulation in
Eq.~\eqref{eq:nss_decoding} extends to cross-domain
decoding as
\begin{equation}
	p_d(\bm{y}\mid\bm{x})
	=
	\int
	\underbrace{
		p_d(\bm{y}\mid\bm{x}_{\mathrm{rel}})
	}_{\text{Behavioral correspondence}}
	\underbrace{
		p_d(\bm{x}_{\mathrm{rel}}\mid\bm{x})
	}_{\text{Signal separation}}
	\,d\bm{x}_{\mathrm{rel}},
	\label{eq:cross_domain_nss}
\end{equation}
where $d$ indexes the recording domain.
According to Eq.~\eqref{eq:nss_posterior},
changes in the distribution of behaviorally
relevant signals $p_d(\bm{x}_{\mathrm{rel}})$
or in behaviorally irrelevant variability
$p_d(\bm{x}\mid\bm{x}_{\mathrm{rel}})$
may alter the signal-separation posterior
$p_d(\bm{x}_{\mathrm{rel}}\mid\bm{x})$.
The behavioral correspondence
$p_d(\bm{y}\mid\bm{x}_{\mathrm{rel}})$
may also change across domains.
Marginal neural distributions alone do not
reveal which of these distributions or
relationships have changed.
Cross-domain decoding must therefore account
for potential changes in both the inference
of relevant signals and their correspondence
with behavior.

Following the taxonomy in
Section~\ref{sec:framework}, we examine how
DA and DG methods seek to preserve or recover
neural--behavioral correspondence and how
their models, objectives, and algorithms
facilitate or limit this process.

\subsection{Domain Adaptation}
\label{subsec:domain_adaptation}

For a single source domain, the data available
for domain adaptation may include labeled
source data, unlabeled target data, and target
data with behavioral supervision:
\begin{equation}
	\begin{aligned}
		\mathcal D_{\mathrm{S}}^L
		&=\{(\bm{x}_i^{\mathrm{S}},
		\bm{y}_i^{\mathrm{S}})\}_{i=1}^{n_{\mathrm{S}}},\\
		\mathcal D_{\mathrm{T}}^U
		&=\{\bm{x}_j^{\mathrm{T}}\}_{j=1}^{n_U},\\
		\mathcal D_{\mathrm{T}}^L
		&=\{(\bm{x}_k^{\mathrm{T}},
		\bm{y}_k^{\mathrm{T},\mathrm{sup}})\}_{k=1}^{n_L}.
	\end{aligned}
	\label{eq:da_data}
\end{equation}
Here $\mathcal D_{\mathrm{T}}^U$ contains
unlabeled target neural data, while
$\mathcal D_{\mathrm{T}}^L$ contains target
neural data with behavioral supervision
$\bm{y}_k^{\mathrm{T},\mathrm{sup}}$,
which may consist of measured behavior
$\bm{y}_k^{\mathrm{T}}$ or estimated
intentions $\tilde{\bm{y}}_k^{\mathrm{T}}$.

To understand why accurate source-domain
decoding may not transfer to the target domain,
we consider a discrepancy-based adaptation
bound.
For a hypothesis class $\mathcal H$ on a
common input space and nonnegative symmetric
losses satisfying the triangle inequality
(e.g., absolute error or zero--one loss),
the following population risk bound holds
for $h\in\mathcal H$
\cite{ben2010theory,mansour2009domain}:
\begin{equation}
	\begin{aligned}
		R_{\mathrm{T}}^\ell(h)
		&\leq R_{\mathrm{S}}^\ell(h)
		+\operatorname{Disc}_{\ell,\mathcal H}
		(P_{\mathrm{S}}^{\bm{X}},
		P_{\mathrm{T}}^{\bm{X}})
		+\lambda_\ell,\\
		\lambda_\ell
		&=\inf_{g\in\mathcal H}
		\left[
		R_{\mathrm{S}}^\ell(g)
		+R_{\mathrm{T}}^\ell(g)
		\right],
	\end{aligned}
	\label{eq:da_bound}
\end{equation}
where $R_d^\ell(h)=
\mathbb E_{(\bm{X},\bm{Y})\sim P_d}
[\ell(h(\bm{X}),\bm{Y})]$
is the population prediction risk, and
$\operatorname{Disc}_{\ell,\mathcal H}$ measures
discrepancy between marginal input distributions
through the supremum of absolute differences
in expected pairwise prediction losses across
the two domains for predictors in $\mathcal H$.
A small $\lambda_\ell$ indicates that a shared
low-risk predictor exists, but does not by
itself ensure that a predictor learned in the
source domain performs well in the target domain.
The bound therefore motivates reducing marginal
input-distribution discrepancy while maintaining
low source-domain risk and low minimum joint
risk $\lambda_\ell$.
In unsupervised domain adaptation, however,
$\lambda_\ell$ cannot generally be estimated
from unlabeled target-domain data alone.

\subsubsection{Supervised and Weakly Supervised Adaptation}
\label{subsubsec:supervised_adaptation}

When target-session behavioral labels or
intention estimates are available, they provide
direct or approximate supervision for decoder
adaptation.
A representative objective combines source
and labeled-target empirical risks:
\begin{equation}
	\begin{aligned}
		\hat h_\alpha
		&\in\arg\min_{h\in\mathcal H}
		\left[
		(1-\alpha)\hat R_{\mathrm{S}}(h)
		+\alpha\hat R_{\mathrm{T}}^L(h)
		\right],\\
		&\qquad 0\leq\alpha\leq1,
	\end{aligned}
	\label{eq:weighted_da_risk}
\end{equation}
where $\hat R_{\mathrm{S}}$ and
$\hat R_{\mathrm{T}}^L$ are empirical risks
computed from source and target data with
behavioral supervision, respectively, and
$\alpha$ controls their relative contributions.
For weakly supervised adaptation, the target
empirical risk is evaluated against estimated
or proxy behavioral labels.
Adaptation may also be implemented by
fine-tuning a source-trained model or
updating only selected model components
using target-domain supervision.

In BMI systems, supervised and weakly
supervised adaptation are commonly implemented
through decoder recalibration.
We discuss dedicated calibration procedures,
strategies for reducing calibration burden,
and self-recalibration as three complementary
aspects of decoder recalibration.

\paragraph{Conventional block-based recalibration.}
Conventional recalibration uses dedicated
open-loop or closed-loop calibration blocks,
with computer assistance when appropriate.
Measured behavior can provide direct
supervision, whereas prescribed targets and
cursor trajectories can be used to estimate
intended movements for decoder refitting
or fine-tuning
\cite{gilja2012high,willett2017comparison}.
Methods such as ReFIT velocity correction and
optimal-feedback-control-based intention
estimation refine behavioral supervision
using assumptions about intended movements
\cite{gilja2012high,shanechi2016robust}.

\paragraph{Rapid recalibration.}
Rapid recalibration aims to reduce dedicated
calibration time or the amount of target-session
data required to restore effective control.
Efficient recursive or automated parameter
updates can accelerate decoder adaptation
\cite{orsborn2012closed,dangi2013design,
	brandman2018rapid}.
Generative data augmentation seeks to improve
the use of limited calibration data
\cite{wen2023rapid}, while multi-context
pretraining provides model parameters or
representations for rapid target-domain
fine-tuning
\cite{ye2023neural,azabou2023unified,yegeneralist}.

\paragraph{Self-recalibration.}
Self-recalibration uses data generated during
normal BMI operation to update the decoder
without requiring dedicated calibration tasks.
Selected targets, cursor trajectories,
interaction outcomes, and user-confirmed
outputs can provide behavioral supervision
or support intention estimation
\cite{bishop2014self,jarosiewicz2015virtual,
	jarosiewicz2016retrospectively,wilson2025long}.
Such methods have supported self-paced typing
across six sessions spanning 42 days without
additional instructed-target calibration
after initial setup
\cite{jarosiewicz2015virtual}, as well as
closed-loop recalibration over approximately
one month \cite{wilson2025long}.
Self-recalibration has also been extended to
speech decoding, with continuous decoder
fine-tuning using participant-confirmed
correct sentences collected during everyday
use, together with historical labeled data
\cite{card2026long}.

Target-domain behavioral supervision can guide
adaptation of relevant-signal extraction or
the mapping from relevant signals to behavior.
Successful recalibration depends on the
reliability of this supervision, the coverage
of target-domain data, and the suitability
of the adaptation model.
Inaccurate intention estimates may bias
decoder updates, while limited calibration
data may insufficiently constrain target-domain
neural--behavioral relationships and increase
the risk of overfitting in flexible adaptation
models.

\subsubsection{Unsupervised Domain Adaptation}
\label{subsubsec:unsupervised_adaptation}

Unsupervised DA (UDA) uses target neural
activity without target behavioral supervision.
Adaptation therefore relies on assumptions
about cross-domain stability or the structure
of distribution shifts.
The objectives of alignment-based adaptation
can be broadly summarized as
\begin{equation}
	\min_{\theta\in\mathcal C}
	\left[
	\eta_{\mathrm S}\mathcal L_{\mathrm{source}}
	+\lambda_{\mathrm{align}}\mathcal L_{\mathrm{align}}
	+\lambda_{\mathrm{aux}}\mathcal L_{\mathrm{aux}}
	\right],
	\label{eq:uda_objective}
\end{equation}
where $\mathcal L_{\mathrm{source}}$ penalizes
source-domain prediction errors,
$\mathcal L_{\mathrm{align}}$ promotes
source--target alignment, and
$\mathcal L_{\mathrm{aux}}$ represents
method-specific objectives, such as neural
reconstruction or cycle consistency.
The nonnegative weights control their
relative contributions.
Here $\theta$ denotes the adaptable parameters,
and $\mathcal C$ specifies structural
constraints, such as frozen pretrained
components or restricted transformations.
The source loss may be omitted when the
source prediction pathway remains fixed
or labeled source data are unavailable
during adaptation.
We organize alignment-based approaches
according to their primary adaptation
mechanisms: transforming neural observations,
aligning learned representations, or adapting
neural-to-latent mappings under shared
latent dynamics.

\paragraph{Signal-space alignment.}
Signal-space methods learn transformations
that map target neural observations into
the source decoder's input space:
\begin{equation}
	\hat{\bm{y}}^{\mathrm{T}}
	=f_{\mathrm{S}}\bigl(
	G_{\mathrm{T}\rightarrow\mathrm{S}}
	(\bm{x}^{\mathrm{T}})
	\bigr),
	\label{eq:signal_alignment}
\end{equation}
where $G_{\mathrm{T}\rightarrow\mathrm{S}}$
is the adaptable transformation and
$f_{\mathrm{S}}$ is the fixed source decoder
(Fig.~\ref{fig5}a).
Successful decoding does not require recovery
of every feature of source-domain neural
activity, provided that behaviorally relevant
information is preserved in a form that the
source decoder can correctly utilize.

Adversarial approaches learn such transformations
by reducing discrepancies between source and
target neural distributions or derived statistics,
without requiring paired observations across
recording domains.
For example, the Adversarial Domain Adaptation
Network (ADAN) learns a transformation of target
neural activity through adversarial matching
of autoencoder reconstruction residuals
\cite{farshchian2019adversarial}.
CycleGAN-based methods learn bidirectional
transformations between source and target
neural activity through adversarial distribution
matching, with cycle-consistency losses
encouraging approximately reversible mappings
\cite{ma2023using}.

\paragraph{Representation-space alignment.}
Rather than directly transforming measured
neural inputs, these methods align latent or
learned representations (Fig.~\ref{fig5}b).
Let $\phi_{\mathrm{S}}$ and $\phi_{\mathrm{T}}$
denote source and target feature extractors,
which may share parameters or be adapted
separately.
With a target-to-source representation map
$A$ and a fixed source behavioral readout
$g_{\mathrm{S}}$, a representative formulation is
\begin{equation}
	\begin{aligned}
		\bm{z}^{\mathrm{S}}
		&=\phi_{\mathrm{S}}(\bm{x}^{\mathrm{S}}),\\
		\bm{z}^{\mathrm{T}}
		&=\phi_{\mathrm{T}}(\bm{x}^{\mathrm{T}}),\\
		\hat{\bm{y}}^{\mathrm{T}}
		&=g_{\mathrm{S}}\bigl(A(\bm{z}^{\mathrm{T}})\bigr).
	\end{aligned}
	\label{eq:representation_alignment}
\end{equation}
Alignment may be implemented by learning
$A$, adapting the feature extractors, or both.
The effectiveness of representation-space
alignment depends on the behavioral information
retained in the source representations and
whether adapted target representations recover
the correspondence required by the source
behavioral readout.

Distribution-based methods align source and
target representations by minimizing a
discrepancy between their distributions.
For fixed feature extractors, a representative
objective is
\begin{equation}
	A^*
	\in\arg\min_A
	\operatorname{Disc}
	\left(
	P_{\mathrm{S}}^{\bm{Z}^{\mathrm{S}}},
	P_{\mathrm{T}}^{A(\bm{Z}^{\mathrm{T}})}
	\right),
	\label{eq:representation_discrepancy}
\end{equation}
where $\operatorname{Disc}$ denotes a
method-specific distribution discrepancy.
Learned generative models can characterize
complex distributions of neural representations
and provide additional constraints for alignment.
ERDiff uses a diffusion model to capture the
spatiotemporal structure of source latent
trajectories and guide target representation
alignment \cite{wang2023extraction}.
FDA employs conditional flow matching for
neural representation learning and adapts
target representations through source-free
likelihood maximization \cite{wang2025flow}.

Other approaches exploit structural
correspondences rather than relying solely
on marginal distribution matching.
Degenhart et al. align factor-analysis loading
matrices through stable electrode correspondences,
constraining the orientation of latent coordinate
systems \cite{degenhart2020stabilization}.
With $\bm{\Lambda}_{\mathrm{S}}$ and
$\bm{\Lambda}_{\mathrm{T}}$ denoting the source
and target loading matrices and $\mathcal I$
the stable-electrode indices, an orthogonal
alignment can be formulated as
\begin{equation}
	\bm{Q}^*
	\in\arg\min_{\bm{Q}^\top\bm{Q}=\bm{I}}
	\left\|
	\bm{\Lambda}_{\mathrm{T}}(\mathcal I,:)\bm{Q}
	-\bm{\Lambda}_{\mathrm{S}}(\mathcal I,:)
	\right\|_F^2.
	\label{eq:loading_procrustes}
\end{equation}
Under this convention, the aligned target
latent coordinates are given by
$\widetilde{\bm{z}}^{\mathrm{T}}
=(\bm{Q}^*)^\top\bm{z}^{\mathrm{T}}$.

\paragraph{Alignment using shared latent dynamics.}
These approaches constrain cross-domain
alignment by assuming shared latent dynamics
and adapting the mappings between neural
observations and latent states
(Fig.~\ref{fig5}c)
\cite{vermani2023leveraging,
	karpowicz2025stabilizing}.

In NoMAD, neural reconstruction and auxiliary
behavioral prediction objectives guide the
learning of source-domain LFADS dynamics.
A behavioral decoder is subsequently trained
to map the Generator states to behavior
\cite{karpowicz2025stabilizing}.
For a representative NoMAD-style architecture,
source and target neural trajectories are
processed through a shared recurrent core:
\begin{equation}
	\begin{aligned}
		\bm{g}_{1:T}^{\mathrm{S}}
		&=F_{\Theta_{\mathrm{sh}}}
		\bigl(
		A_{\omega_{\mathrm{S}}}
		(\bm{x}_{1:T}^{\mathrm{S}})
		\bigr),\\
		\bm{g}_{1:T}^{\mathrm{T}}
		&=F_{\Theta_{\mathrm{sh}}}
		\bigl(
		A_{\omega_{\mathrm{T}}}
		(\bm{x}_{1:T}^{\mathrm{T}})
		\bigr),\\
		\hat{\bm{r}}_{1:T}^{\mathrm{T}}
		&=B_{\nu_{\mathrm{T}}}
		(\bm{g}_{1:T}^{\mathrm{T}}),\\
		\hat{\bm{y}}_{1:T}^{\mathrm{T}}
		&=f_{\psi_{\mathrm{sh}}}
		(\bm{g}_{1:T}^{\mathrm{T}}).
	\end{aligned}
	\label{eq:shared_dynamics_model}
\end{equation}
Here $F_{\Theta_{\mathrm{sh}}}$ denotes the
shared pretrained recurrent core, including
the recurrent inference and Generator networks.
$A_{\omega_{\mathrm{S}}}$ is the source read-in,
while $A_{\omega_{\mathrm{T}}}$ includes
target-specific alignment and read-in operations.
The sequence $\bm{g}_{1:T}^d$ denotes the
Generator hidden states in domain $d$.
$B_{\nu_{\mathrm{T}}}$ maps target Generator
states to predicted neural firing rates, while
$f_{\psi_{\mathrm{sh}}}$ is the fixed source
behavioral decoder.

During target adaptation, the pretrained
recurrent networks and behavioral decoder
remain fixed, while the target alignment
network, read-in, and neural firing-rate
readout are updated
\cite{karpowicz2025stabilizing}.
The adaptation objective combines target neural
reconstruction with alignment of Generator-state
distributions:
\begin{equation}
	\min_{\omega_{\mathrm{T}},\nu_{\mathrm{T}}}
	\left[
	\mathcal L_{\mathrm{rec}}^{\mathrm{T}}
	+\lambda_{\mathrm{align}}
	\mathcal L_{\mathrm{align}}
	\left(
	\bar P_{\mathrm{S}}^g,
	\bar P_{\mathrm{T}}^g
	\right)
	\right],
	\label{eq:shared_dynamics_objective}
\end{equation}
where $\mathcal L_{\mathrm{rec}}^{\mathrm{T}}$
is the Poisson negative log-likelihood of
target neural observations given predicted
firing rates, and $\bar P_{\mathrm{S}}^g$
and $\bar P_{\mathrm{T}}^g$ denote the
aggregated Generator-state distributions.
NoMAD approximates these distributions as
multivariate Gaussians and minimizes their
KL divergence, thereby encouraging alignment
of their first- and second-order statistics.
The frozen recurrent core further constrains
target-state inference through the learned
temporal dynamics.
The usefulness of this constraint depends on
whether the shared model adequately represents
the temporal structures required for decoding
across domains.

\paragraph{Neural--behavioral correspondence and alignment ambiguity.}
The three alignment strategies seek to enable
the transfer of source-trained decoders to
the target domain.
From the signal-separation perspective,
such transfer can be understood under the
assumption of an invariant behavioral
correspondence,
$p_{\mathrm{S}}(\bm{y}\mid\bm{x}_{\mathrm{rel}})
=p_{\mathrm{T}}(\bm{y}\mid\bm{x}_{\mathrm{rel}})$.
Under this assumption,
Eq.~\eqref{eq:cross_domain_nss} implies that
any cross-domain difference in
$p_d(\bm{y}\mid\bm{x})$ on the common input
support must arise from differences in
the signal-separation posterior
$p_d(\bm{x}_{\mathrm{rel}}\mid\bm{x})$.

Many of the preceding methods seek to
compensate for such changes by matching
marginal distributions of neural observations
or learned representations.
However, even perfect alignment of marginal
neural distributions does not guarantee
alignment of neural--behavioral conditional
distributions
\cite{david2010impossibility,zhao2019learning}:
\begin{equation}
	\begin{aligned}
		P_{\mathrm{S}}^{\bm{X}}
		&=P_{\mathrm{T}}^{\widetilde{\bm{X}}}\\
		&\not\Rightarrow
		P_{\mathrm{S}}^{\bm{Y}\mid\bm{X}}
		=P_{\mathrm{T}}^{\bm{Y}\mid\widetilde{\bm{X}}},
	\end{aligned}
	\label{eq:uda_identifiability}
\end{equation}
where $\widetilde{\bm{X}}$ denotes aligned
target neural signals.
From the signal-separation perspective,
even with identical marginal distributions,
the signal-separation posteriors conditioned
on source and aligned target neural signals
may differ, potentially leading to different
neural--behavioral conditional distributions
despite an invariant behavioral correspondence.

The limitation of marginal alignment persists
in representation space.
Consider the case in which the learned
representations are intended to capture
behaviorally relevant signals.
Even if the true marginal distribution of
relevant signals is invariant across domains,
matching the marginal distribution of the
estimated target-domain relevant signals to
that of the source-domain relevant signals
does not guarantee recovery of the correct
target-domain signal-separation posterior:
\begin{equation}
	\begin{aligned}
		P_{\mathrm{S}}^{\bm{X}_{\mathrm{rel}}}
		&=P_{\mathrm{T}}^{\bm{X}_{\mathrm{rel}}}
		=P_{\mathrm{T}}^{\widetilde{\bm{X}}_{\mathrm{rel}}}\\
		&\not\Rightarrow
		p_\theta(\bm{x}_{\mathrm{rel}}\mid\bm{x})
		=p_{\mathrm{T}}(\bm{x}_{\mathrm{rel}}\mid\bm{x}).
	\end{aligned}
	\label{eq:uda_nss_ambiguity}
\end{equation}
Here $\widetilde{\bm{X}}_{\mathrm{rel}}$
denotes the relevant signals estimated by
the adaptation model, and
$p_\theta(\bm{x}_{\mathrm{rel}}\mid\bm{x})$
denotes the corresponding model-induced
conditional distribution given target neural
observations.
The induced marginal density is
\begin{equation}
	p_{\theta,\mathrm{T}}(\bm{x}_{\mathrm{rel}})
	=
	\int
	p_\theta(\bm{x}_{\mathrm{rel}}\mid\bm{x})
	p_{\mathrm{T}}(\bm{x})\,d\bm{x}.
	\label{eq:uda_nss_marginal}
\end{equation}
Different signal-separation posteriors may
induce the same marginal distribution while
yielding different behavioral conditional
distributions under the same behavioral
correspondence.
Thus, marginal alignment alone cannot guarantee
accurate target-domain decoding.

Additional structural constraints can help
reduce alignment ambiguity by restricting
the space of candidate transformations.
Cycle consistency constrains the reversibility
of signal-space transformations, stable
electrode correspondences provide anchors
for latent-space alignment, and shared
latent dynamics constrain the temporal
structure of inferred representations.
Informative distributional structure can
also restrict candidate transformations.
For example, Dyer et al. exploited asymmetries
in movement distributions to constrain
neural-to-behavior mappings by matching
decoded outputs to a reference behavioral
distribution in an unpaired decoding setting
\cite{dyer2017cryptography}.
Such constraints do not, however, generally
guarantee recovery of the correct
neural--behavioral correspondence.

Finally, the shared behavioral correspondence
assumed above may itself fail across domains.
In such cases, even accurate recovery of
behaviorally relevant signals may not suffice
for transferring the source behavioral readout.
Decoder transfer may then require additional
transformations or adaptation of the behavioral
readout.

\subsection{Domain Generalization}
\label{subsec:domain_generalization}

Domain generalization (DG) seeks accurate
decoding in previously unseen recording domains
without target-specific adaptation.
Let $\mathcal E_{\mathrm{tr}}=\{d_1,\ldots,d_K\}$
denote the observed source domains, each with
joint distribution $P_d$.
If future domains are modeled as draws from
a distribution $\mathcal Q$, a natural
generalization objective is to minimize the
expected prediction risk across domains:
\begin{equation}
	R_{\mathrm{DG}}^\ell(h)
	=\mathbb E_{d\sim\mathcal Q}[R_d^\ell(h)].
	\label{eq:dg_target_risk}
\end{equation}
Since $\mathcal Q$ and the risks of unseen domains
are unknown, this objective cannot be evaluated
directly during training.
DG therefore relies on variability represented
in the source domains and assumptions about
potential changes in unseen domains.
We distinguish two complementary strategies:
robust training via data diversification
and stability-oriented feature selection
and representation learning.

\paragraph{Robust training via data diversification.}
These methods expose decoders to diverse
recording conditions through historical data
or simulated perturbations.
Multi-session training typically minimizes
a weighted empirical prediction risk:
\begin{equation}
	\hat h
	\in\arg\min_{h\in\mathcal H}
	\sum_{d\in\mathcal E_{\mathrm{tr}}}
	w_d\hat R_d(h),
	\qquad
	w_d\geq0,\quad
	\sum_d w_d=1.
	\label{eq:dg_pooled_training}
\end{equation}
Pooled training may improve robustness to
neural variability, but it does not explicitly
enforce cross-domain invariance.
Its effectiveness depends on whether the
learned predictor can accommodate differences
in neural--behavioral relationships across
domains.

Perturbation-based training further diversifies
the training data by simulating recording changes.
A representative objective is
\begin{equation}
	\min_{h\in\mathcal H}
	\mathbb E_{\substack{
			(\bm{X},\bm{Y})\sim P_{\mathrm{tr}}\\
			a\sim\mathcal A}}
	\left[
	\ell\bigl(h(\tau_a(\bm{X})),\bm{Y}\bigr)
	\right],
	\label{eq:dg_augmentation}
\end{equation}
where $P_{\mathrm{tr}}$ denotes the pooled
source training distribution and $\tau_a$
denotes a perturbation parameterized by $a$,
sampled from the augmentation distribution
$\mathcal A$.
These perturbations simulate recording changes,
such as firing-rate variations and channel loss,
without changing the associated behavioral labels.
Their effectiveness depends on whether the
simulated perturbations capture plausible
recording changes while retaining sufficient
information for behavioral decoding.

Sussillo et al. trained a recurrent decoder
using accumulated multi-session recordings
and synthetic firing-rate perturbations,
demonstrating robustness to naturally occurring
recording changes and simulated electrode loss
\cite{sussillo2016making}.
Multi-context pretraining extends data
diversification across recording sessions,
subjects, and tasks
\cite{ye2023neural,azabou2023unified,yegeneralist}.
Such training can support cross-domain
generalization, although evaluations involving
target-domain fine-tuning constitute domain
adaptation rather than domain generalization.

\paragraph{Stability-oriented feature selection and representation learning.}
Invariant prediction and invariant risk
minimization provide general frameworks for
learning stable predictive relationships
across domains
\cite{peters2016causal,arjovsky2019invariant}.
Related approaches in BMI decoding seek to
identify neural features or learn representations
that remain informative about behavior despite
recording changes.
For example, extending beyond spike-based
features, Chandrasekaran et al. selected
intracortical broadband features based on
the consistency of their task-related modulation
and maintained a fixed LSTM movement-intention
classifier for several months without retraining
\cite{chandrasekaran2026neuroprosthesis}.

Representation learning can use contrastive,
adversarial, or consistency-based objectives
to encourage robustness to recording changes
while maintaining behavioral predictability.
A representative objective is
\begin{equation}
	\min_{\phi,g}
	\left[
	\mathcal L_{\mathrm{dec}}(g\circ\phi)
	+\lambda_{\mathrm{inv}}
	\mathcal L_{\mathrm{inv}}(\phi,g)
	\right],
	\label{eq:dg_invariant_learning}
\end{equation}
where $\phi$ extracts neural representations,
$g$ predicts behavior, $\mathcal L_{\mathrm{dec}}$
measures behavioral prediction error, and
$\mathcal L_{\mathrm{inv}}$ denotes method-specific
regularization of neural representations or
behavioral predictions.

Yang et al. combined neural data augmentation
with contrastive learning to encourage
consistent latent representations across
simulated recording conditions, improving
offline cross-day decoding
\cite{yang2024increasing}.
Jude et al. proposed SABLE, which combines
behavioral supervision with adversarial neural
reconstruction through gradient reversal to
encourage behaviorally predictive representations
less sensitive to session-specific variability.
The study reported cross-session generalization
to held-out sessions without decoder recalibration
\cite{jude2022robust}.
Wei et al. combined teacher--student prediction
consistency under simulated channel loss with
separate velocity, direction, and speed decoders
to improve cross-day generalization
\cite{wei2026self}.

From the signal-separation perspective,
cross-domain stability and behavioral relevance
are distinct properties of neural structures.
Stable structures need not carry behavioral
information, and structures that change across
domains may remain informative about behavior.
Invariance constraints may therefore suppress
useful information if they remove behaviorally
informative variability.
As in domain adaptation, marginal representation
alignment does not guarantee a stable
representation--behavior relationship.
Characterizing the stability and variability
of behaviorally relevant and irrelevant neural
structures across observed domains can inform
assumptions about unseen domains and guide
the design of decoders that preserve
behaviorally relevant information while
remaining robust to anticipated neural
variability.

\subsection{Synthesis and Implications}
\label{subsec:cross_domain_synthesis}

Cross-domain decoding methods differ in the
information available to address neural
nonstationarity.
Target-domain behavioral supervision can guide
adaptation of neural--behavioral relationships,
whereas UDA relies on unlabeled target neural
data and assumptions about cross-domain
changes in neural--behavioral relationships.
DG must anticipate future changes using source
data and structural assumptions.
The suitability of these methods therefore
depends on the nature of cross-domain changes
and the information available to resolve them.

The signal-separation perspective further
distinguishes different sources of cross-domain
decoding instability.
Even when behaviorally relevant structures
and their relationships with behavior remain
stable, changes in irrelevant variability may
disrupt the extraction of behaviorally relevant
information.
In this case, decoder design should focus on
robustness to irrelevant changes while preserving
relevant information.
When the distribution of behaviorally relevant
signals changes across domains, it is important
to distinguish changes in neural encoding
from those arising from differences in
behavioral distributions.
Comparing behaviorally relevant neural
structures across domains under the same
behavioral conditions can help identify
which structures remain stable and
how the remaining structures change.
These findings can guide decoder design
to exploit stable structures and accommodate
cross-domain changes.
If the behavioral correspondence itself
changes, decoder transfer may additionally
require adaptation of the mapping from
relevant signals to behavior.

The type of change alone does not determine
which decoding strategy is appropriate.
Target-domain behavioral supervision may be
necessary even when only irrelevant variability
changes, if unlabeled neural data and structural
assumptions are insufficient to determine an
appropriate adaptation.
Conversely, changes in relevant structures may
be accommodated without target-domain supervision
when these changes can be inferred from
available data and structural assumptions.
Understanding the structures of behaviorally
relevant and irrelevant signals and how they
change across domains can therefore inform
the selection and design of cross-domain
decoding strategies.

Reliable cross-domain evaluation requires
clearly defined evaluation protocols and
transparent reporting of target-domain data
access and model selection procedures.
For supervised and weakly supervised DA,
studies should report the source, amount,
and construction of target-domain supervision
and the partitioning of adaptation, validation,
and test data.
For UDA, the data and criteria used for
hyperparameter and checkpoint selection should
be reported, since using target-domain behavioral
labels for model selection introduces supervision
into the evaluation pipeline.
UDA evaluations should also distinguish
transductive settings, which allow access to
unlabeled target test inputs during adaptation,
from inductive settings, which evaluate on target
samples excluded from adaptation.
For DG, target test domains should be excluded
from model training, model selection, and
target-specific preprocessing parameter
estimation.

In addition to the matched evaluation conditions
discussed in Section~\ref{subsec:within_domain_synthesis},
cross-domain comparisons should account for
differences in target-domain data access,
supervision, and adaptation budgets.
Benchmarks such as FALCON facilitate comparisons
through predefined data splits, controlled
target-domain data access, and standardized
decoding metrics \cite{karpowicz2024few}.
Longitudinal closed-loop evaluations complement
standardized offline evaluations by assessing
long-term decoding stability and recalibration
burden during BMI use.

Beyond performance evaluation, the assumptions
about neural stability and cross-domain changes
underlying existing decoding methods warrant
systematic empirical investigation.
Separating neural signals across recording
sessions under the same experimental conditions
and comparing the statistical and dynamical
structures of the estimated components can
help assess whether and how behaviorally
relevant and irrelevant structures change
across sessions.
Further analyses of the relationships between
relevant signals and behavior can assess the
stability of behavioral correspondence.
Longitudinal datasets such as LINK provide
valuable resources for such investigations
\cite{temmar2025link}.
Such investigations can test and refine existing
assumptions and guide decisions about which
neural structures to preserve and which changes
to accommodate in cross-domain decoder design.

\begin{figure*}[t]
	\centering
	\includegraphics[scale=1]{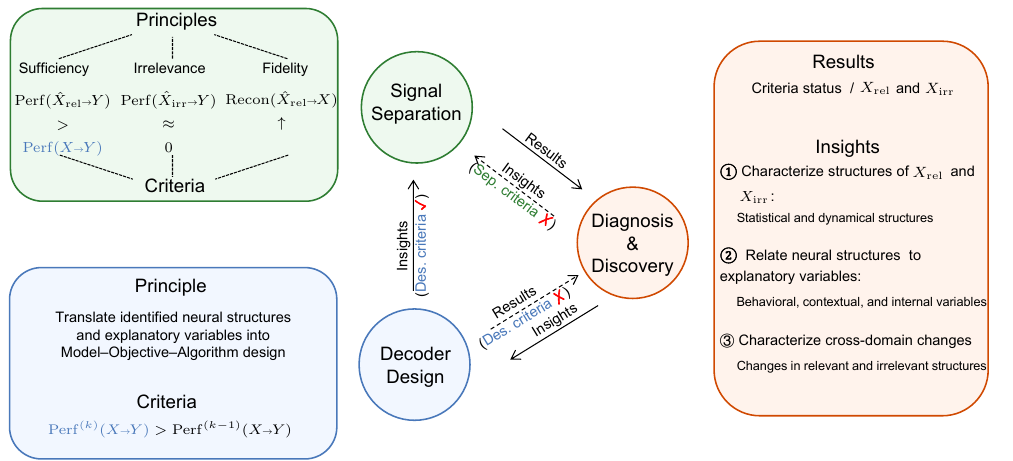}
	\caption{
		Separation--Diagnosis--Design (SDD) loop for neural decoding.
		Signal separation estimates behaviorally relevant and irrelevant
		neural components and evaluates their sufficiency, irrelevance,
		and fidelity.
		Diagnosis characterizes their statistical and dynamical structures,
		investigates explanatory factors, and examines cross-domain changes.
		These findings guide decoder design through the
		model--objective--algorithm triad.
		Evaluations of separation quality and decoding performance
		provide feedback for iterative refinement.
	}
	\label{fig6}
\end{figure*}

\section{The Separation--Diagnosis--Design Loop:
	A Research Roadmap}
\label{sec:sddloop}

The preceding sections reviewed within-domain
and cross-domain BMI decoders through the lenses
of neural signal separation and the
model--objective--algorithm triad.
These analyses highlight a fundamental difficulty:
the structures of behaviorally relevant and
irrelevant neural signals and their changes
across domains remain incompletely understood.
Decoding performance alone provides limited
insight into these structures, while
characterizing them does not automatically
translate into improved decoding performance.
These challenges motivate a systematic approach
that connects neural signal analysis with
decoder development.

We propose the
\emph{Separation--Diagnosis--Design (SDD) loop},
an iterative framework integrating neural
signal separation, diagnosis and discovery,
and decoder design (Fig.~\ref{fig6}).
The framework first estimates behaviorally
relevant and irrelevant neural signals, then
characterizes their statistical and dynamical
structures, investigates potential explanatory
factors, and examines whether and how these
structures and their relationships with behavior
change across domains.
The resulting findings inform the design of
decoder models, objectives, and algorithms.
Evaluations of separation quality and decoding
performance guide iterative refinement.
Through this process, the SDD loop aims to
deepen our understanding of neural encoding
and guide the development of more accurate
and robust BMI decoders.

\subsection{Signal Separation}

Single-trial signal separation can facilitate
the characterization of statistical and
dynamical structures in neural activity
that may be obscured by trial averaging.
Although trial averaging can improve the
signal-to-noise ratio of mean neural responses,
it relies on repeated trials and
can obscure trial-specific variations important
for encoding analysis and behavioral decoding.
Single-trial separation instead seeks to
distinguish behaviorally relevant activity
from irrelevant variability while retaining
their respective structures for subsequent
analysis.

Performing separation in neural signal space,
rather than solely in latent space, offers
several advantages for analyzing neural activity.
First, signal-level estimates retain a direct
correspondence with recorded neurons or channels,
allowing neuronal response properties to be
compared before and after separation.
Second, mapping latent representations back to
neural signal space can reduce ambiguities
associated with arbitrary latent coordinate
parameterizations.
Third, signal-level estimates can help relate
model-derived findings to experimental
interventions targeting neurons or neural
populations.

A fundamental challenge in neural signal
separation is that the true behaviorally
relevant and irrelevant components are generally
unobservable, complicating both signal extraction
and evaluation.
Guided by the ideal separation conditions in
Section~\ref{sec:framework} and inspired by
d-VAE \cite{li2024revealing}, we consider three
empirical criteria: sufficiency, irrelevance,
and fidelity.

First, decoding performance from the estimated
relevant signals should exceed that achieved
by the strongest raw-signal decoding baseline
under the same evaluation conditions,
providing empirical evidence of behavioral
sufficiency.
Although the data processing inequality implies
that, for a fixed extraction model, signals
extracted solely from neural observations
cannot contain more behavioral information
than the observations themselves, reducing
behaviorally irrelevant variability can
facilitate the utilization of behavioral
information under constraints on training
data, model capacity, and learning algorithms,
thereby improving decoding performance.

Second, decoding performance from the residual
signals alone should be as low as possible,
as assessed using competitive decoders.
Strict statistical independence between
the residual signals and behavior, however,
may be difficult to achieve in practice.
For example, even after accurately recovering
the behavior-dependent mean of Poisson spike
counts, the residual variance remains
behavior-dependent.
Residual normalization can help assess
whether residual predictability is attributable
to mean-dependent variability.
Nevertheless, assessing residual predictability
provides a valuable means of detecting potentially
overlooked behavioral information.

Third, subject to the sufficiency and irrelevance
criteria, the estimated relevant signals should
preserve neuronal response properties as
faithfully as possible to facilitate subsequent
encoding analyses.
Neural structures, such as those redundant
for behavioral prediction, may be retained
if doing so improves fidelity without
compromising the first two criteria.
These empirical criteria provide a basis for
evaluating candidate decompositions and can be
supplemented by criteria specific to the research
objectives.

Guided by these criteria, we advocate a
performance-driven approach to signal extraction
that employs expressive models while avoiding
unnecessarily restrictive structural assumptions.
The aim is to retain rich neural structures
without prematurely restricting them to
prespecified encoding relationships.

Let $\widehat{\bm{X}}_{\mathrm{rel}}$ denote the
estimated relevant signals and
$\widehat{\bm{X}}_{\mathrm{irr}}
=\bm{X}-\widehat{\bm{X}}_{\mathrm{rel}}$
the corresponding residuals.
Inspired by d-VAE \cite{li2024revealing},
signal extraction can be guided by minimizing
an objective of the form
\begin{equation}
	\mathcal{E}(\bm{X},\widehat{\bm{X}}_{\mathrm{rel}})
	+\mathcal{R}(\widehat{\bm{X}}_{\mathrm{rel}},
	\widehat{\bm{X}}_{\mathrm{irr}};\bm{Y}),
	\label{eq:performance_driven_separation}
\end{equation}
where $\mathcal{E}$ promotes signal fidelity.
Crucially, $\mathcal{R}$ is designed to maximize
decoding performance from the estimated relevant
signals and may additionally penalize behavioral
predictability from the residual signals.
Decoding performance thus serves not only as an
engineering objective but also as an empirical
criterion for evaluating the suitability of
separated signals for subsequent analysis.

Other strategies for identifying behaviorally
relevant structures include progressively refining
encoding models as our understanding of neural
encoding advances, and prioritized learning
approaches, such as PSID and DPAD, which identify
behaviorally relevant latent dynamics before
modeling additional neural dynamics
\cite{sani2021modeling,sani2024dissociative}.
These strategies can complement performance-driven
signal separation by providing structural
hypotheses or mechanisms for prioritizing
behaviorally relevant information.

Signal separation is an inverse problem whose
identifiability generally relies on structural
or distributional assumptions
\cite{khemakhem2020variational}.
The performance-driven extraction strategy and
the empirical criteria described above constrain
the space of admissible decompositions but may
not uniquely identify the true signal components.
Moreover, even when the underlying generative
model is identifiable, intrinsic neural variability
may introduce irreducible uncertainty in
single-trial signal estimation.
We therefore regard signal separation as the
first step in an iterative research process,
with separated signals serving as model-dependent
estimates rather than ground truth.
A deeper understanding of the structural and
statistical properties of behaviorally relevant
and irrelevant activity through subsequent
diagnosis can inform more appropriate modeling
assumptions and separation constraints,
thereby improving identifiability and signal
estimation in subsequent iterations.

\subsection{Diagnosis and Discovery}
\label{sec:sdd_diagnosis}

Diagnosis and discovery aim to characterize
the structures of separated neural signals,
investigate their explanatory factors, and
examine whether and how these structures and
their relationships with behavior change across
domains.
The goal is to develop quantitative models that
faithfully characterize and explain the structures
and variability of neural activity, favoring
simplicity and interpretability without
compromising explanatory adequacy.

First, we characterize the statistical and
dynamical properties of the estimated relevant
and irrelevant signals, including single-neuron
response statistics and distributions
\cite{churchland2010stimulus,ghanbari2019modeling},
population dependencies and information structure
\cite{berkes2008characterizing,shimazaki2012state,
	narayanan2005redundancy}, as well as temporal
correlations, spectral characteristics, and state
evolution
\cite{baker2001synchronization,churchland2012neural}.
These properties can be investigated through two
complementary approaches: exploratory analysis
and model-based diagnosis.
Exploratory analysis uses techniques such as
data visualization and descriptive statistics
to identify potentially important neural
structures.
Model-based diagnosis quantitatively compares
separated signals with predictions from
hypothesis-driven models to identify unexplained
structures and test the underlying modeling
assumptions.

For the estimated behaviorally relevant signals,
we examine whether existing encoding and dynamical
models adequately characterize their structures.
Controlled model comparisons and ablation studies
can help identify limitations of existing
structural assumptions and determine which model
components are important for capturing these
structures.
For the estimated behaviorally irrelevant signals,
we investigate their structures to inform more
accurate modeling of neural variability.
We additionally examine whether they contain
information about the target behavior and
identify structures carrying such information
to guide further refinement of signal extraction.

For example, using d-VAE, Li et al. reassessed
linear encoding properties after signal separation
and found that linear encoding models had limited
explanatory power even for the estimated
behaviorally relevant signals.
Further analyses revealed substantial
nonlinearly decodable behavioral information
masked by behaviorally irrelevant signals
in both neurons with weak linear tuning
and low-variance population dimensions.
The estimated behaviorally irrelevant signals
also exhibited substantial variability and
nontrivial population structure, rather than
resembling isotropic noise \cite{li2024revealing}.
These findings illustrate how signal separation
can reveal neural structures that are difficult
to characterize from raw recordings.

Second, we seek explanatory factors beyond
the target behavioral variables, including
auxiliary behaviors, task contexts, and internal
states.
For the estimated behaviorally relevant
signals, neural structures not adequately
captured by sufficiently expressive encoding
models conditioned solely on the target
behavior may motivate the search for
additional explanatory factors.
Such structures may reflect the modulation
of target-behavior encoding by additional
factors or their contributions to neural
activity retained to improve signal fidelity.
For the estimated behaviorally irrelevant
signals, we investigate factors that account
for their statistical and dynamical structures.
Identifying these factors can inform encoding
models that account for their individual
and interactive effects on neural activity.

Candidate explanatory factors can be proposed
based on existing knowledge of the task, behavior,
and neural mechanisms, or suggested by the
characteristics of the identified neural structures.
Their explanatory roles can be assessed through
statistical association analyses and controlled
model comparisons, examining both their individual
contributions and their interactions with the
target behavior.
Controlled experiments can further test the
resulting hypotheses.

For example, Wang et al. observed distinct neural
tuning properties for strokes and pen lifts during
handwriting, suggesting limitations of encoding
models based solely on two-dimensional kinematics.
They incorporated multidimensional handwriting
measurements from healthy participants, including
three-dimensional velocity, grip force, writing
pressure, and electromyographic signals, into
encoding analyses of neural activity recorded
during attempted handwriting.
They evaluated the explanatory contributions of
these variables through model comparisons, and
incorporating decoded writing pressure alongside
three-dimensional velocity further improved
character recognition \cite{wang2026cortical}.
Using trial-averaged neural responses, Kunz et al.
identified a motor-intent-related neural dimension
that distinguished attempted from inner speech.
Removing this dimension impaired speech-condition
discrimination while largely preserving word
decoding accuracy \cite{kunz2025inner}.
These studies illustrate how identifying additional
explanatory factors can refine our understanding
of neural encoding and inform decoder design,
either by improving target decoding or by enabling
the discrimination of different behavioral states.

Third, we examine whether and how neural structures
in behaviorally relevant and irrelevant signals
change across domains.
Building on previous studies of cross-session
neural stability
\cite{flint2016long,gallego2020long,
	degenhart2020stabilization}, we compare the
statistical and dynamical properties of separated
signals using visual inspection, descriptive
statistics, and quantitative similarity or
discrepancy measures.
When interpreting cross-domain differences
in separated signals, it is important to
consider differences in behavioral distributions,
recorded neural populations, and potential
biases introduced by signal separation.
Comparisons between shared and domain-specific
models can further assess which neural
structures remain stable and which require
domain-specific characterization.
Comparisons of the relationships between relevant
signals and behavior across domains can assess
the stability of behavioral correspondence.
These analyses provide an empirical basis for
identifying stable neural structures, characterizing
cross-domain changes, and assessing the assumptions
underlying cross-domain decoding methods.

\subsection{Decoder Design}
\label{sec:sdd_design}

Decoder design translates diagnostic findings
into model structures and learning objectives
that facilitate the utilization of behaviorally
relevant information while accounting for
irrelevant variability and neural nonstationarity.

First, the statistical and dynamical structures
identified through diagnosis can inform the design
of both generative and discriminative decoders.
For generative decoders, these structures can be
explicitly modeled through appropriate probability
distributions, encoding functions, population
dependencies, and state evolution equations.
Previous studies have improved decoding performance
by modeling structures characterized from raw
neural recordings, including neural population
dynamics \cite{kao2015single} and stimulus- or
movement-dependent spike-count variability
\cite{ghanbari2019modeling}.
Signal separation may enable more precise
characterization of previously identified
neural structures and reveal structures
that have been obscured in raw recordings,
providing a stronger basis for generative modeling.
For discriminative decoders, structures identified
in behaviorally relevant signals can inform
architectural inductive biases and auxiliary
learning objectives that facilitate the extraction
and utilization of behaviorally relevant
information.
Structures identified in behaviorally irrelevant
signals can guide targeted data augmentation and
regularization.
For example, generative models of irrelevant
variability, accounting for its dependencies
on relevant signals when present, can be used
to augment training data with realistic
neural variability.
Regularization, in contrast, can explicitly
penalize decoder sensitivity to identified
patterns of irrelevant variability when such
sensitivity is unnecessary for behavioral
inference.

Second, identified explanatory factors and their
effects on neural activity can guide decoder design.
For generative decoders, these factors and their
interactions with the target behavior can be
explicitly incorporated into encoding models to
better characterize neural--behavioral
relationships.
When observable during decoding, these factors
can be incorporated as observed covariates;
otherwise, they may be modeled as latent variables
and inferred or marginalized during behavioral
inference.
For discriminative decoders, the effects of
these factors on neural activity can inform
model architectures, learning objectives,
and training strategies.
When these factors introduce behaviorally
irrelevant variability, targeted data
augmentation, adversarial learning, and
representation constraints can help reduce
its impact on decoding.
When information about these factors is useful
for target-behavior decoding, the factors can
serve as additional model inputs if observable
during both training and decoding. If observable
only during training, they can provide auxiliary
supervision for model learning or be used to
train models that infer these factors from
neural observations and utilize the inferred
values during decoding.

Third, cross-domain diagnosis can guide the
design of domain adaptation and generalization
strategies.
Characterizing changes in irrelevant variability
can inform realistic data augmentation,
robustness-inducing regularization, and
domain-specific observation modeling.
Identifying stable neural structures and
characterizing changes in relevant signals
can guide the design of shared and
domain-specific model components and
structural constraints for alignment.
Changes in behavioral correspondence can
motivate adaptation of the behavioral readout.

\subsection{Validation and Iteration}
\label{sec:sdd_iteration}

The SDD loop is guided by evaluations of
separation quality and decoding performance.
The former assesses the estimated signals
against the separation objectives, whereas the
latter evaluates the practical utility of
diagnosis-guided decoder design.

Separation quality is evaluated using the
sufficiency, irrelevance, and fidelity criteria
defined above.
Satisfying these criteria provides a stronger
empirical basis for subsequent diagnosis and
decoder design.
Failure to satisfy these criteria does not
preclude exploratory diagnosis and may reveal
limitations of the separation model, guiding
refinement of modeling assumptions, learning
objectives, and separation constraints.
Diagnostic findings should be interpreted in
light of potential separation errors and
model-induced distortions.

Decoding performance provides a complementary
feedback mechanism for iterative refinement.
Starting from the strongest raw-signal baseline,
newly designed decoders are compared with the
best-performing decoder from previous iterations
on test data under matched evaluation
conditions.
If decoding performance improves reliably, the
improved decoder is adopted as the new benchmark.
It can be used to evaluate the decoding performance
of subsequently extracted signals, while its
design principles can be incorporated into
the separation model to further improve
signal separation.
Otherwise, the current best-performing decoder
is retained, and the diagnostic findings,
modeling assumptions, and design choices
are reassessed.
Scientific findings may remain valuable even
when their incorporation into a decoder does not
improve performance on the target task.

Separation model development, exploratory diagnosis,
decoder design, and model selection should follow
the evaluation and data-access protocols discussed
in the preceding sections.
Diagnostic findings should be validated on
independent data.
Evaluation should reflect the intended application,
whether the goal is to improve within-domain
accuracy, cross-domain robustness, or closed-loop
BMI performance.

Improvements in decoding performance support
the practical utility of diagnosis-guided design
but do not by themselves establish the validity
of the underlying scientific hypotheses.
These hypotheses can be tested through independent
neural data, controlled model comparisons, and,
where appropriate, targeted experiments.
Through these iterative evaluations and
refinements, the SDD loop seeks to advance our
understanding of neural encoding and guide the
development of more accurate and robust BMI
decoders.

\section{Conclusion}
\label{sec:conclusion}

This review examined intracortical BMI decoding
across within- and cross-domain settings through
two complementary lenses: neural signal separation
and the model--objective--algorithm triad.
Together, these perspectives reveal how
modeling assumptions, learning objectives,
and algorithms shape the utilization of
behaviorally relevant information and the
handling of irrelevant variability.
Our analyses show that accurate modeling
of marginal neural distributions need not
yield accurate decoding, and that cross-domain
marginal alignment need not recover the correct
neural--behavioral correspondence.
These findings highlight the importance of
understanding the structures of behaviorally
relevant and irrelevant neural signals and
their changes across domains.

Building on these insights, we proposed the
Separation--Diagnosis--Design (SDD) loop
as an iterative research roadmap.
Guided by empirical separation criteria,
the SDD loop estimates behaviorally relevant
and irrelevant neural signals, characterizes
their statistical and dynamical structures,
investigates explanatory factors and
cross-domain changes, and uses these findings
to inform decoder design.
Evaluations of separation quality and
decoding performance guide iterative
refinement, complemented by independent
validation of the underlying scientific
hypotheses.
By linking neural structure analysis with
decoder development, the SDD loop aims to
deepen our understanding of neural encoding
and guide the development of more accurate
and robust BMI decoders.

\section*{Acknowledgment}
The authors used ChatGPT (OpenAI) to assist with language editing during manuscript preparation.
This work was partly supported by grants from the National Natural Science Foundation of China (62336007, U25D9015), the Starry Night Science Fund of Zhejiang University Shanghai Institute for Advanced Study (SN-ZJU-SIAS-002), and the Fundamental Research Funds for the Central Universities.

\bibliographystyle{IEEEtran}
\bibliography{myrefs}

\end{document}